\documentclass[aps,prl,reprint,superscriptaddress,longbibliography,showpacs,amsmath,amssymb,twocolumn,floatfix]{revtex4-2}
\usepackage{graphicx}
\usepackage{bm}
\usepackage{color}
\usepackage[normalem]{ulem}
\usepackage{amsmath}
\usepackage[normalem]{ulem}
\usepackage{times}
\usepackage{lineno}
\newcommand{\rxx}{$R_{xx}$}
\newcommand{\rxy}{$R_{xy}$}

\newcommand{\Bperp}{$B_{\perp}$}
\newcommand{\wse}{WSe$_2$}

\newcommand{\nunit}{$\times10^{12}$\,cm$^{-2}$}
\newcommand{\Dunit}{mV/nm}

\newcommand{\titlename}{Doping-hysteretic anisotropy in rhombohedral graphene}
\newcommand{\SISec}{Supplementary Section}

\usepackage[colorlinks=true]{hyperref}  
\hypersetup{
    unicode=false,          
    pdftoolbar=true,        
    pdfmenubar=true,        
    pdffitwindow=false,     
    pdfstartview={FitH},    
    pdftitle={\titlename},    
    pdfauthor={},     
    pdfsubject={},   
    pdfcreator={},   
    pdfproducer={}, 
    pdfkeywords={} {} {}, 
    pdfnewwindow=true,      
    colorlinks=true,       
    linkcolor=blue, 
    citecolor=blue,        
    filecolor=magenta,      
    urlcolor=blue           
} 
\usepackage{cleveref}

\begin{document}

\linenumbers

\title{\titlename}

\author{Jin Zhao}
\affiliation{Department of Physics, Emory University, Atlanta, GA 30322, USA}
\author{Lauren I. Massaro}
\affiliation{Department of Physics, Emory University, Atlanta, GA 30322, USA}
\author{Haoran Yan}
\affiliation{Department of Chemistry, Emory University, Atlanta, GA 30322, USA}
\author{Yudong Wu}
\affiliation{Department of Physics, Emory University, Atlanta, GA 30322, USA}
\author{Kenji Watanabe}
\affiliation{Research Center for Electronic and Optical Materials, National Institute for Materials Science, 1-1 Namiki, Tsukuba 305-0044, Japan}
\author{Takashi Taniguchi}
\affiliation{Research Center for Materials Nanoarchitectonics, National Institute for Materials Science, 1-1 Namiki, Tsukuba 305-0044, Japan}
\author{Yao Wang}
\affiliation{Department of Chemistry, Emory University, Atlanta, GA 30322, USA}
\author{Jiang-Xiazi Lin}
\email{jiangxiazi.lin@emory.edu}
\affiliation{Department of Physics, Emory University, Atlanta, GA 30322, USA}

\date{\today}

\begin{abstract}
    Rhombohedral multilayer graphene provides a crystalline flat-band platform for strongly correlated electrons and the competing orders they generate. Here, we use angle-resolved transport measurements to uncover a non-magnetic electronic order that breaks rotational symmetry in rhombohedral hexalayer graphene. This order manifests as an extreme resistance anisotropy that activates when the Fermi level crosses a van Hove singularity and persists as a hysteretic memory during a wide range of doping sweeps. By tracking its evolution under an out-of-plane magnetic field and near an orbital ferromagnetic phase, we reveal a phenomenological competition between the anisotropic order and orbital magnetism: the anisotropic order is suppressed when valley polarization dominates, but re-enters near field compensation. These results reveal a hidden electronic order in rhombohedral graphene that parallels the phenomenology of intertwined orders.
\end{abstract}

\maketitle

Flat-band two-dimensional materials have become a versatile platform for understanding and engineering interaction-driven quantum phases\,\cite{bistritzer2011moire, andrei2021marvels}. Among them, rhombohedral multilayer graphene (RMG) has recently emerged as a particularly clean and tunable realization, in which low-energy electronic states form flat bands through the hybridization of stacked $p_z$ orbitals. The carrier density $n$ and out-of-plane displacement field $D$ provide continuous control over both the band structure and the associated quantum geometry\,\cite{bernevig2025berry, patri2025family}. Experiments have revealed a remarkably rich phase diagram, including isospin ferromagnetism\,\cite{zhou2021half, zhou2022isospin, han2023orbital}, integer and fractional Chern insulator phases\,\cite{sha2024observation,han2024large,lu2024fractional, lu2025extended, xie2025tunable, aronson2025displacement}, and unconventional superconductivity with potential chiral pairing\,\cite{zhou2021superconductivity, zhou2022isospin, han2025signatures, choi2025superconductivity, qin2025stripe,xie2026magnetic,okounkova2026anomalous}. As in related moir\'e systems, these phases are widely interpreted as consequences of strong correlations among the flat-band electrons.

In strongly correlated systems, a recurring feature is the emergence of intertwined orders, because charge, spin, orbital, and lattice degrees of freedom inherently couple across comparable energy and length scales. Driven by the same underlying electronic interactions, these ordering instabilities exhibit complex coexisting and competing relations, such that suppressing the dominant phase directly unleashes a subleading counterpart\,\cite{fradkin2015colloquium, davis2013concepts}. In cuprates, for example, spin-density-wave and charge-density-wave (CDW) orders are intimately intertwined with $d$-wave superconductivity\,\cite{ghiringhelli2012long, comin2015symmetry}. Similar intertwinement between symmetry-breaking density waves and magnetism is widely manifested in quasi-two-dimensional platforms, such as Kagome metals and rare-earth tritellurides\,\cite{zheng2022emergent, wang2023quantum, teng2023magnetism, ru2008effect}. Likewise, signatures of intertwined superconductivity and inter-valley coherent phases have been observed in twisted bilayer and trilayer graphene\,\cite{nuckolls2023quantum, kim2023imaging}. These phenomena together indicate a common theme across strongly correlated materials that density-wave order, magnetism, and superconductivity are deeply intertwined.

Most work on RMG has focused on phases with explicit magnetic signatures, particularly the cascades of isospin-symmetry-broken states at high displacement fields. In those regions of the phase diagram, dominant ferromagnetism can obscure subleading non-magnetic instabilities. Here, we use angle-resolved transport measurements to uncover a hidden rotational-symmetry-breaking order in a regime where orbital ferromagnetism is minimized. We observe extreme resistance anisotropy that onsets when the Fermi level crosses the van Hove singularity (VHS) and exhibits doping hysteresis. This doping-hysteretic anisotropy can be suppressed by an external magnetic field, competing with the field-induced Chern insulating state. This order is also suppressed when entering an orbital ferromagnetic regime, and re-emerges near the coercive field, where the orbital ferromagnetic state becomes least stable. These observations can be accounted for by a phenomenological model involving the coupling between the electronic order to an anharmonic lattice distortion.

\begin{figure*}
\centering
\includegraphics[width=\linewidth]{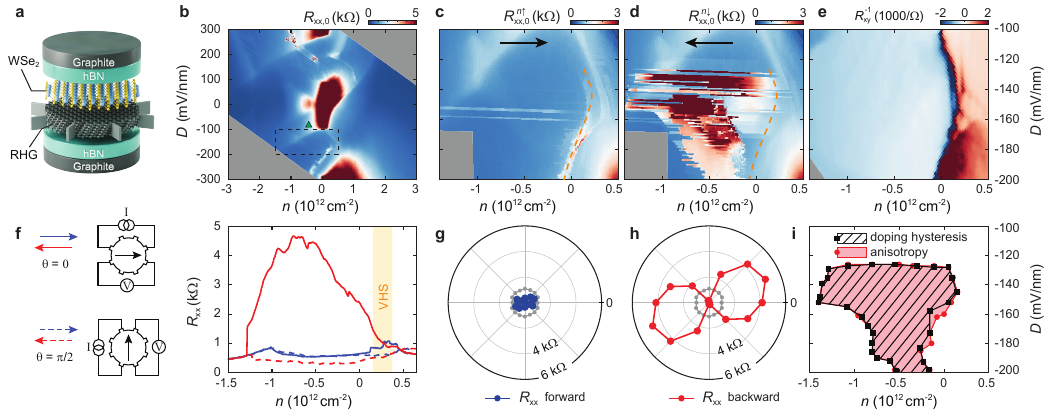}\vspace{-3mm}
\caption{\label{fig1} {\bf{Doping hysteresis and extreme anisotropy.}} \textbf{a}, Schematic of the dual-gated rhombohedral hexalayer graphene device with eight-lead sunflower geometry for angle-resolved transport measurements. \textbf{b}, Longitudinal resistance \rxx\ as a function of $n$ and $D$ measured at 16\,mK. \textbf{c},\textbf{d}, Zoom-in of the dashed-box region in \textbf{b}, showing \rxx\ during forward (\textbf{c}) and backward (\textbf{d}) doping sweeps. Data in \textbf{b} to \textbf{d} are taken at the current direction $\theta=0$. \textbf{e}, Inverse Hall resistance antisymmetrized at $\pm3.5$\,T, where the sign reversal marks the van Hove singularity. Gray areas in \textbf{b} to \textbf{e} are beyond the gating limits. \textbf{f}, Doping hysteresis loops measured at $D=-139$\,\Dunit\  for $\theta=0$ (solid) and $\pi/2$ (dashed, normalized) with forward (blue) and backward (red) sweeps. The schematics on the left show the corresponding measurement configurations. \textbf{g},\textbf{h}, Full angular dependence of \rxx\ at $n=-0.36$\,\nunit\ and $D=-139$\,\Dunit\ during the forward (\textbf{g}) and backward (\textbf{h}) sweeps. Gray dots show \rxx\ measured at 10\,K as an isotropic reference. Data in \textbf{g} and \textbf{h} are normalized by the 30\,K data to remove geometric effects. \textbf{i}, Phase space of doping hysteresis (shaded area) and anisotropy of the backward sweep (pink area).}
\end{figure*} 

\section{Sample and angle-resolved measurement}

Our device consists of a rhombohedral hexalayer graphene in proximity to a monolayer tungsten diselenide (\wse), which is encapsulated by hexagonal boron nitride layers and dual graphite gates, enabling independent control of $n$ and $D$ (Fig.~\ref{fig1}a). See \textbf{Methods} and Supplementary Section I for device fabrication details. The \wse\ layer provides inequivalent surface environments to the electrons localized on the top and bottom graphene layers.

To search for potential subleading orders with rotational symmetry breaking, we etch the stack into a circular disk with eight electrodes (Fig.~\ref{fig1}a). This design allows us to choose different source-drain leads to inject current along different in-plane directions (denoted by $\theta$) with an angular resolution of $\pi/8$. For each fixed $\theta$, the corresponding voltage probes are used to measure the longitudinal resistance, $R_{xx,\theta}$ and the transverse resistance, $R_{xy,\theta}$. Throughout this work, the baseline $\theta=0$ is defined with respect to the fabricated device geometry (see \SISec\ I). 

\section{Anisotropy and hysteresis triggered by VHS}

Selecting the direction at $\theta=0$, we measure the longitudinal resistance \rxx\ as a function of $n$ and $D$ at 16\,mK (Fig.~\ref{fig1}b). The features near charge neutrality broadly agree with previous studies of RMG, including the layer-antiferromagnetic correlated insulator phase at small $|D|$ and the layer-polarized band insulator at large $|D|$\,\cite{shi2020electronic, zhang2011spontaneous,han2024large}. Notably, in the intermediate negative-$D$ regime, previous studies reported a quantum anomalous Hall insulator driven by strong correlations and spin-orbit coupling\,\cite{han2024large, sha2024observation}. In our sample, however, \rxx\ remains finite throughout the dashed-box region, indicating that the system is semimetallic rather than forming the anticipated time-reversal-symmetry-broken state. In the following, we focus on this regime and identify a hidden anisotropic order that resolves this discrepancy.

Notably, \rxx\ in the semimetallic region described above exhibits pronounced doping hysteresis. Along the forward sweep toward charge neutrality, \rxx\ remains below 1\,k$\Omega$, consistent with the semimetallic behavior (Fig.~\ref{fig1}c). In contrast, during the backward sweep toward hole doping, \rxx\ rises sharply above 3\,k$\Omega$ and maintains highly resistive over a broad range of doping (red areas in Fig.~\ref{fig1}d). This behavior is distinct from the doping hysteresis caused by charge transfer at van der Waals interfaces or by defect-state charging\,\cite{ju2014photoinduced, liu2025dynamic, waters2025anomalous}. 
Instead, the hysteresis in our sample is triggered only when the forward-backward sweep crosses a distinct doping boundary, marked by the orange dashed line in Figs.~\ref{fig1}c,d (see \SISec\ III). By examining the Hall resistance at finite magnetic field (Fig.~\ref{fig1}e), we identify this special boundary as the VHS of the underlying band structure, manifested by a sign reversal of \rxy\,\cite{xu2021tunable}. This VHS-triggered onset indicates that the observed hysteresis is not a generic sweep artifact, but is likely tied to an enhanced electronic instability driven by the large density of states near the VHS. 

\begin{figure*}[!t]
\centering
\includegraphics[width=\linewidth]{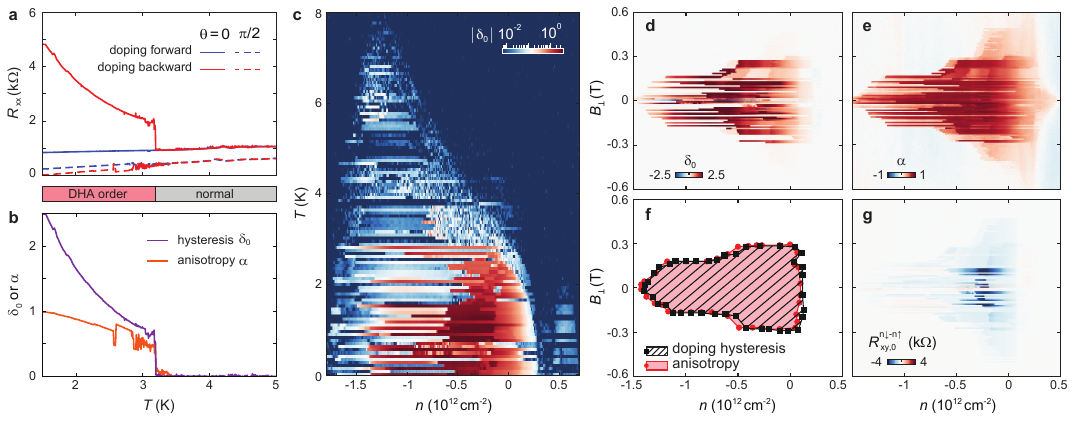}\vspace{-3mm}
\caption{\label{fig2} \textbf{Temperature and magnetic-field suppression of doping-hysteretic anisotropy.} \textbf{a}, Heating curves of \rxx. Solid and dashed curves correspond to current applied along $\theta=0$ and $\pi/2$, respectively. All curves are taken at $n=-0.41$\nunit, which is reached during a forward (blue) or backward (red) doping sweep at low temperature. \textbf{b}, Temperature dependence of the hysteresis index $\delta_0$ (purple) and anisotropy index $\alpha$ (orange) extracted from \textbf{a}. The inset between \textbf{a} and \textbf{b} indicates phases assigned at the corresponding temperatures. \textbf{c}, Hysteresis index $\delta_0$ as a function of doping and temperature, measured with $\theta=0$ by sweeping $n$ continuously and slowly raising $T$. \textbf{d}, Hysteresis index and \textbf{e}, anisotropy index as functions of doping and out-of-plane magnetic field \Bperp. \textbf{f}, Phase boundaries extracted from \textbf{d} and \textbf{e}. \textbf{g}, Difference in $R_{xy,0}$ between forward and backward doping sweeps. All data are measured at $D=-139$\,\Dunit.
}
\end{figure*}

A striking feature of this high-resistance state is its extreme anisotropy. Figure~\ref{fig1}f compares the doping hysteresis loops measured with current applied along $\theta=0$ and $\theta=\pi/2$. In the forward sweep, \rxx\ remains small for both directions, indicating a semimetallic state. In the backward sweep, however, the response becomes strongly anisotropic, with $R_{xx,0}$ exceeding $R_{xx,\pi/2}$ by an order of magnitude. The full angular dependence of this anisotropy is mapped in Fig.~\ref{fig1}g for the forward sweep and in Fig.~\ref{fig1}h for the backward sweep. In reference to the high-temperature isotropic state (gray data), the sample enters an extremely anisotropic state during backward sweep with its hard axis near $\theta=0$, manifested as the enhanced resistance in Fig.~\ref{fig1}d and \ref{fig1}f (see detailed analysis in \SISec\ II).

To further establish the connection between the onset of doping hysteresis and anisotropy, we analyze both features across a broad $n$-$D$ phase space in Fig.~\ref{fig1}i. We define a hysteresis index $\delta_0$ and an anisotropy index $\alpha$ (see \textbf{Methods}) and identify the hysteretic region and anisotropic region by $\delta_0 > 0.5$ and $\alpha > 0.5$, respectively. Strikingly, these two regions coincide throughout the $n$-$D$ phase space. This agreement supports the conclusion that the doping hysteresis is not an independent phenomenon, but rather the transport signature of an anisotropic ordered state triggered by the electronic instability near the VHS. In the following sections, we refer to this state as the doping-hysteretic anisotropy (DHA) state.

\section{Temperature and magnetic field suppression}

To examine the thermal effect of the DHA state, we measure the temperature dependence of \rxx\ by ramping to a fixed $n_0=-0.41$\nunit\ through forward or backward doping sweeps at low temperature, followed by heating at a constant rate (Fig.~\ref{fig2}a). When $n_0$ is reached during a forward doping sweep, \rxx\ is small along both $\theta=0$ and $\theta=\pi/2$ directions and increases with temperature (blue solid and dashed curves), consistent with the semimetallic nature. In contrast, when $n_0$ is reached during a backward doping sweep, \rxx\ measured along the easy axis ($\theta=\pi/2$) remains small (red dashed curve), whereas \rxx\ along the hard axis ($\theta=0$) is larger by an order of magnitude and decreases upon heating (red solid curve), consistent with the DHA order. Fitting this red solid curve yields a thermal activation gap of $0.25$\,meV, reflecting the energy scale of this order (see \SISec\ IV). We further show that this DHA order can be reproduced after several large-current annealing tests (see \SISec\ V), which supports its interpretation as a spontaneous order rather than an effect of domain inhomogeneity\,\cite{sheekey2026visualizing}.

These $R$-$T$ curves show that the two defining signatures of the DHA state, namely the doping hysteresis quantified by the index $\delta_0$ and the anisotropy quantified by the index $\alpha$, are suppressed simultaneously as the temperature increases (Fig.~\ref{fig2}b). At this particular doping, both indices vanish at the same critical temperature of approximately 3.2\,K, which agrees with the gap extracted from the thermal activation behavior and further supports that doping hysteresis and anisotropy originate from the same hidden order. We then extend this temperature-dependent analysis over the full doping range. As shown in Fig.~\ref{fig2}c, the DHA phase, identified by a finite $\delta_0$, forms a dome-like region in the $n-T$ phase space.

Next, we investigate the magnetic properties of the DHA state by repeatedly sweeping the doping while slowly varying the out-of-plane magnetic field \Bperp. Figures~\ref{fig2}d and \ref{fig2}e show the resulting evolution of the hysteresis and anisotropy indices for $D=-139$\,\Dunit. The doping range with sizable $\delta_0$ and $\alpha$ narrows with increasing \Bperp, and both indices collapse to zero at $|B_\perp|\sim 0.3$--$0.5$\,T. We extract their phase boundaries using the same criteria as in  Fig.~\ref{fig1}i. As shown in Fig.~\ref{fig2}f, the hysteretic and anisotropic regimes again overlap closely throughout the $n$-$B_\perp$ phase space, demonstrating that they are two manifestations of the same DHA order, which is suppressed by an external magnetic field.

The $B_\perp$ dependence of transverse resistance provides an additional means to probe the magnetic properties of the DHA state. In a valley-polarized state with spontaneous time-reversal symmetry breaking, the sign of $R_{xy}^{n\downarrow}-R_{xy}^{n\uparrow}$ reflects the orbital magnetization and is expected to reverse at opposite \Bperp\,\cite{Sharpe2019, Polshyn20201N2, lin2022spin}. Here, however, this sign remains the same at opposite \Bperp\ (Fig.~\ref{fig2}g), verifying that the doping hysteresis here is qualitatively different from those associated with orbital ferromagnetism. Angle-resolved measurements further reveal that this small residual \rxy\ arises from misalignment between the current direction and the principal axis of the anisotropic conductivity tensor (see \SISec\ II). This behavior confirms the non-magnetic nature of the DHA state.

\begin{figure}[!t]
\includegraphics[width=\linewidth]{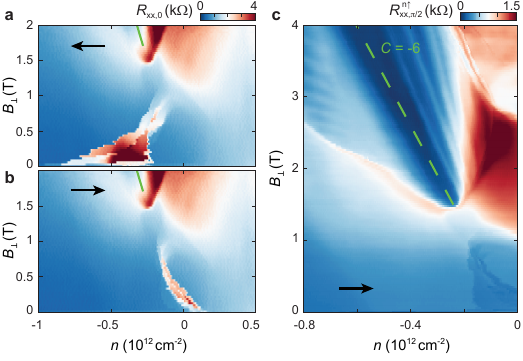}
\caption{\label{fig3} \textbf{Competition between doping-hysteretic anisotropy and field-induced Chern insulating state.} \textbf{a},\textbf{b} \rxx\ as a function of doping $n$ and magnetic field \Bperp\ measured along $\theta=0$ during backward (\textbf{a}) and forward (\textbf{b}) doping sweeps. \textbf{c}, \rxx\ as a function of $n$ and $B_\perp$ measured along $\theta=\pi/2$. In all panels, the displacement field is $D=-173$\,\Dunit, and the green dashed lines indicate the St\v{r}eda slope corresponding to a Chern number $\mathcal{C}=-6$.}
\end{figure}

The suppression of the DHA state by out-of-plane magnetic field is reproducible across a wide range of displacement field outlined in Fig.~\ref{fig1}i. At a more negative $D=-173$\,\Dunit, apart from the resistance enhancement during backward doping sweep (Fig.~\ref{fig3}a), the doping-hysteric behavior becomes slightly more complicated: a secondary hysteretic feature is visible above the VHS during forward sweep (Fig.~\ref{fig3}b). This secondary branch does not represent a separate order, but is instead another manifestation of the same DHA state (see \SISec\ XI for explanation). As $|B_\perp|$ increases, these two hysteretic branches disappear simultaneously, which again confirms the sensitivity of the DHA state to magnetic field.

\section{Competition with orbital ferromagnetism}

Once the DHA is fully suppressed by magnetic field, a Chern insulating phase emerges above $1.5$\,T (Fig.~\ref{fig3}c). Both the slope of this state and the quantized value of \rxy\ (see \SISec\ VI) yield a Chern number of $\mathcal{C}=-6$, consistent with the number of graphene layers\,\cite{han2024large,sha2024observation}. Due to the emergence of the non-magnetic DHA order, this valley-polarized Chern state does not extend to zero field, which explains the absence of quantum anomalous Hall effect in our device\,\cite{han2024large,sha2024observation}. Their mutual exclusion shows that the DHA order is not merely suppressed by magnetic field, but it competes directly with the orbital-ferromagnetic instability.

\begin{figure*}
\centering
\includegraphics[width=\linewidth]{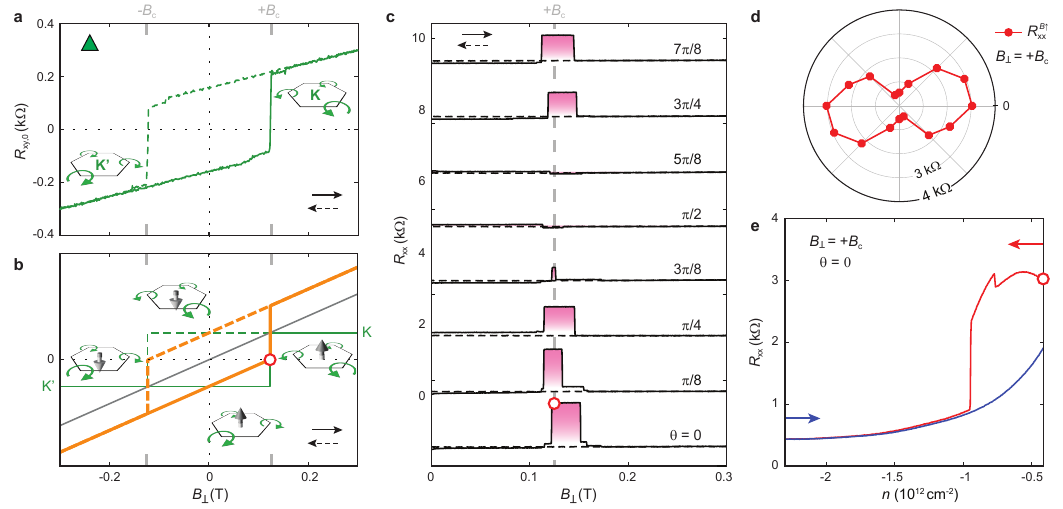}\vspace{-3mm}
\caption{\label{fig4} {\textbf{Re-entrance of the doping-hysteretic anisotropy state near compensation of orbital magnetization.}} \textbf{a}, Magnetic hysteresis loop of \rxy\ in the orbital ferromagnetic phase at $n=-0.41$\nunit\ and $D=-81$\,\Dunit, corresponding to the green triangle in Fig.~\ref{fig1}b. Gray vertical bars mark the coercive fields at $B_c=\pm0.125$\,T. \textbf{b}, Schematic illustration of the external field (gray), orbital polarization (green), and total effective field (orange) corresponding to the magnetic hysteresis loop in \textbf{a}. \textbf{c}, \rxx\ measured along different current angles $\theta$ during the magnetic hysteresis loop at the same $n$ and $D$ as in \textbf{a}. Only the $B_\perp>0$ half of the loop is shown for clarity. Anisotropy near compensation is highlighted with pink shades. \textbf{d}, Angular dependence of \rxx\ at $+B_c$ in the forward magnetic sweep. \textbf{e}, Doping sweep initiated from the anisotropic state (red dot in \textbf{c}). Red and blue curves denote the backward and forward doping sweeps, respectively. Data in all panels are measured at $T=2.5$\,K.}
\end{figure*} 

To reveal this competition more directly, we tune the system  into an orbital-ferromagnetic phase by setting the displacement field to $D=-81$\,\Dunit, marked by the triangle in Fig.~\ref{fig1}b. In this regime, the magnetic character is evident from the anomalous Hall hysteresis  shown in Fig.~\ref{fig4}a. Starting from a $K'$-polarized state at large negative field, sweeping \Bperp\ through zero and then to the positive coercive field $+B_c$ causes the valley polarization to switch to $K$, accompanied by a sign reversal of the anomalous Hall signal. The effective field experienced by the carriers, $B_{\rm eff}$, is determined by a combined impact of the external magnetic field \Bperp\ and the orbital-ferromagnetic exchange interaction, as illustrated schematically in Fig.~\ref{fig4}b. When the external field \Bperp\ is close to zero, the spontaneous valley polarization keeps $B_{\rm eff}$ finite, preventing the emergence of the DHA state. The absence of doping hysteresis at this value of $D$ in Fig.~\ref{fig1} is therefore a direct manifestation of the competition between the DHA and the orbital-ferromagnetic phase.

As \Bperp\ approaches $+B_c$ from below, the field-induced Zeeman gap progressively compensates the orbital-ferromagnetic gap in the $K'$-polarized state. As a result, the effective field $B_{\rm eff}$ is reduced within a narrow window near $+B_c$, reaching a minimum (red dot on the yellow line in Fig.~\ref{fig4}b). This compensation weakens the suppression of the DHA by $B_{\rm eff}$, allowing the order to re-emerge. This is precisely what is observed during the forward field sweep: as shown by the solid lines in Fig.~\ref{fig4}c, \rxx\ exhibits a pronounced angle-dependent hump near $+B_c$ (shaded in pink). Figure \ref{fig4}d extracts this angular-dependent \rxx\ to reflect the extreme anisotropy. The underlying mechanism is reminiscent of the Jaccarino--Peter effect, in which a similar compensation effect enables reentrant superconductivity in heavy-fermion systems\,\cite{jaccarino1962ultra, meul1984observation}. By contrast, the same anisotropy is absent when \Bperp\ approaches $+B_c$ from above during the backward field sweep (dashed lines in Fig.~\ref{fig4}c), because the system remains $K$-polarized with a large $B_{\rm eff}$ (dashed lines in Fig.~\ref{fig4}b).  

To test that this re-entrant anisotropy is indeed the DHA order, we examine the doping dependence when  anisotropy reappears near the minimum of $B_{\rm eff}$. The anisotropic state is prepared through a field sweep from $B_\perp\ll-B_c$ to $+B_c$ (red dot in Fig.~\ref{fig4}c). Then we fix \Bperp\ and vary the doping. During the backward doping sweep, the system remains in a relatively high-resistance state, as shown by the red curve in Fig.~\ref{fig4}e. At $n\sim -1$\,\nunit, however, the resistance drops abruptly, suggesting the disappearance of the anisotropic order. After this relaxation, we then reverse the doping sweep and move toward charge neutrality. As shown by the blue curve in Fig.~\ref{fig4}e, \rxx\ remains in the low-resistance branch and does not recover the anisotropic high-resistance state. This doping hysteresis qualitatively agrees with the observations discussed in Figs.~\ref{fig1} to \ref{fig3} and therefore confirms the re-entrant DHA order. Together, the magnetic hysteresis at $D=-81$\,\Dunit\ and the re-entrance of the DHA order provide strong evidence that the DHA is a subleading intertwined order relative to orbital ferromagnetism.

\section{Potential theoretical explanations}

The VHS-triggered doping hysteresis observed in our experiments closely parallels the recently reported hysteretic behavior in TaIrTe$_4$, where Raman measurements identified a lattice instability as the microscopic origin\,\cite{tang2026bistable}. Motivated by this analogy, we develop a phenomenological model in which an electronic order is coupled to a lattice distortion (see \SISec\ VII for details, and also Ref.~\onlinecite{yan2026anharmonic}). In this framework, Fermi-surface nesting near the VHS of RMG enhances the susceptibility toward a rotational-symmetry-breaking state, which manifests as anisotropic resistivity\,\cite{qin2025stripe,nguyen2025hierarchy}. Coupling to a structurally unstable lattice further allows the order to be imprinted into an anharmonic metastable lattice configuration. Once established, this lattice distortion retains as a memory of the ordered state and prevents the electronic order from immediately relaxing as the doping moves away from the VHS, where the DOS and electronic susceptibility have substantially decreased.

This phenomenological model captures the main experimental features of the DHA state. First, the coupling between charge order and lattice anharmonicity naturally reconciles two otherwise distinct observations: the  onset of anisotropy at the VHS  and the broad doping hysteresis persisting far away from the VHS. Second, it accounts for the competition between the DHA state and orbital ferromagnetism. Any time-reversal-symmetry-breaking order weakens the nesting condition and reduces the electronic susceptibility, thereby destabilizing the DHA state (see \SISec\ IX). Finally, this framework implies that the DHA state, understood as an imprint of the electronic order into the lattice memory, should be highly sensitive to the stability of the van der Waals interface. This expectation is consistent with the observation that the DHA behavior appears only on the negative-$D$ side of the $n-D$ phase space (see Fig.~\ref{fig1}b), where charge carriers concentrate on the bottom graphene surface adjacent to hBN. On the positive-$D$ side, in contrast, charge carriers concentrate on the top graphene surface, where the \wse-proximity-induced spin-orbit coupling plays the analogous role as the magnetic field, suppressing the formation of the DHA state (see \SISec\ XII).

\section{Discussions}

To summarize, our angle-resolved transport measurements uncover a rotational-symmetry-breaking, non-magnetic electronic order in rhombohedral graphene. This order is triggered when the Fermi level crosses the VHS, and retains a hysteretic memory over a broad doping range, likely through the coupling between the electronic and the lattice order. By demonstrating its exclusion with valley polarization and its re-emergence near field-compensation, we reveal that this hidden order is intimately intertwined with orbital magnetism.

At a phenomenological level, this behavior is reminiscent of the intertwined CDW and magnetic orders widely discussed in cuprates, nickelates, and Kagome metals, and therefore suggests that RMG may likewise host a density-wave-like intertwined order that is typically hidden beneath the dominant orbital ferromagnetism. By analogy with other correlated materials, such intertwined behavior may also be relevant to the emergence of superconductivity\,\cite{kozii2019nematic,chou2025intravalley, nguyen2026coexisting}. 

Distinguished from previously reported rotational-symmetry-breaking states in twisted and crystalline few-layer graphenes\,\cite{jiang2019chargeorder,Kerelsky2019tblg,cao2020nematicity,zhang2024nonreciprocity,qin2025stripe}, the anisotropy observed in this work is switchable by doping hysteresis and spans a broad doping range, suggesting an important role of anharmonic lattice degrees of freedom. The impact of phonon in rhombohedral graphene is also supported by near-field optical measurements\,\cite{zan2024electron} and a narrow linear-$R$-$T$ regime above the melting temperature in our sample (see \SISec\ IV). Further spectroscopic probes, such as Raman or nanoARPES measurements\,\cite{zhang2025moire, tang2026bistable}, will therefore be crucial for deterministically identifying the microscopic origin. Our phenomenological model  leaves room for alternative or coexisting mechanisms. For example, domain inhomogeneity may play a role in the random termination of the hysteresis loops at the large-hole-doping ends (see \SISec\ X)\,\cite{sheekey2026visualizing}, although it cannot account for the combined current-annealing results and re-entrant anisotropy. Moreover, underlying strains may play a role in selecting the easy axis orientation of the spontaneous anisotropic order when triggered by the VHS.

\section{Methods}

\subsection{Device fabrication}

Graphene, \wse, and hBN flakes were prepared by mechanical exfoliation onto SiO$_2$/Si substrates. The graphene layer number was determined by tapping-mode atomic force microscopy (AFM) using an Oxford Asylum Jupiter AFM system. To identify the rhombohedral domain, we combined scanning Kelvin probe microscopy (SKPM)-mode in AFM and Raman spectroscopy with a 632.8\,nm excitation laser. The selected rhombohedral domain was subsequently isolated by AFM cutting with piezoresponse force microscopy (PFM) mode (see \SISec\ I).

The van der Waals heterostructure was assembled using a standard dry-transfer technique with a poly (bisphenol A carbonate) (PC) / polydimethylsiloxane (PDMS) stamp. The stacking sequence is: hBN, graphite, hBN (27.7\,nm), monolayer WSe$_2$, rhombohedral hexalayer graphene, hBN (52.8\,nm), graphite (from top to bottom). To avoid forming a moiré superlattice and to ensure the observed phenomena arise from the crystalline RMG, the long straight edges of the graphene and hBN flakes were intentionally misaligned. After assembly, the heterostructure was patterned into a sunflower geometry using standard electron-beam lithography and reactive-ion etching processes. Cr/Au (2\,nm/100\,nm) electrodes were deposited by electron-beam evaporation.

\subsection{Transport measurements}

Transport measurements were performed in a Bluefors LD250 dilution refrigerator with a base temperature of 16\,mK. Stanford Research Systems SR860 lock-in amplifiers were used both to generate a low-frequency constant current source (37.08\,Hz, 5\,nA) and to measure the longitudinal and Hall voltages. The actual current was monitored across a 10\,k$\Omega$ resistor connected in series with the source-drain electrodes. Gate voltages were applied using Keithley 2400 source meter and Yokogawa GS200 voltage generator. All measurement lines were filtered using Mini-Circuits VLFX-80+ LTCC low-pass filters at room temperature and a QDevil filter at low temperature. To suppress fluctuations, we applied a small out-of-plane magnetic field of 50\,mT during the nominal zero-field mappings.

The carrier density $n$ and displacement field $D$ were independently controlled using the top- and bottom-gate voltages, $V_\mathrm{t}$ and $V_\mathrm{b}$, through the relations $n = (C_\mathrm{t} V_\mathrm{t} + C_\mathrm{b} V_\mathrm{b})/e$, and $D = (C_\mathrm{t} V_\mathrm{t} - C_\mathrm{b} V_\mathrm{b})/2\varepsilon_0$. Here, $C_\mathrm{t}$ and $C_\mathrm{b}$ denote the capacitances of the top and bottom hBN layers, respectively, $e$ is the elementary charge, and $\varepsilon_0$ is the vacuum permittivity. The gate capacitances were determined using the antisymmetrized Hall resistance measured at $B_\perp = \pm 0.6$\,T and further verified by quantum oscillations at $D=0$.

\subsection{Hysteresis and anisotropy characterization}

To quantify the doping hysteresis, we define a dimensionless index $\delta_0$ based on the doping sweeps measured along $\theta=0$, as
\begin{equation}\label{eq:delta}
    \delta_0\equiv (R_{xx,0}^{n\downarrow}-R_{xx,0}^{n\uparrow})/1600\,\Omega\,,
\end{equation}
where the denominator is chosen as a characteristic resistance scale above the low-resistance branch. With this definition, $\delta_0>0.5$ is a good threshold to characterize the presence of doping hysteresis. 

Similarly, to quantify the resistance anisotropy, we define a normalized anisotropy index
\begin{equation}\label{eq:alpha}
\alpha\equiv(R_{xx,0}^{n\downarrow}-cR_{xx,\pi/2}^{n\downarrow})/(R_{xx,0}^{n\downarrow}+cR_{xx,\pi/2}^{n\downarrow})\,.
\end{equation}
Here, the constant factor $c$ is to compensate for the extrinsic geometric asymmetry of the device. Throughout the paper, we use $c=2.13$ which is determined from the ratio between $R_{xx,0}$ and $R_{xx,\pi/2}$ when the sample is tuned to a non-hysteretic regime  away from the DHA state (see detailed analysis in \SISec\ II). With this definition, $\alpha$ reflects the intrinsic rotational symmetry of the electronic state and $\alpha>0.5$ is a good threshold to characterize the presence of anisotropy.

\section*{Data availability}
The data that support the findings of this study are available from the corresponding authors upon reasonable request.

\section*{Acknowledgments}
This work is primarily supported by the startup funds from Emory University. The authors thank Sergei Urazhdin for support with the electron-beam lithography system, Jennifer Rieser for the atomic force microscopy.
The authors thank Hui Deng for the initial Raman spectroscopy measurement. They also thank J.I.A. Li, Allan MacDonald, Wangqian Miao, Aaron Sharpe, Andrea Young, and Ziyan Zhu for insightful discussions. J.-X. L. thanks Lowell Ramsey, Alan Fannin, Leah Stephens and Scottye Davis for the initial lab renovation and setup. H.Y. and Y.Wang acknowledge support from the Air Force Office of Scientific Research Young Investigator Program under grant FA9550-23-1-0153 and from the Scialog Grant No. SA-QMI-2025-081b through Research Corporation for Science Advancement. K.W. and T.T. acknowledge support from the CREST (JPMJCR24A5), JST and World Premier International Research Center Initiative (WPI), MEXT, Japan. Device fabrication was performed in part at the Georgia Tech Institute for Matter and Systems, a member of the National Nanotechnology Coordinated Infrastructure (NNCI), which is supported by the National Science Foundation (ECCS-2025462). The simulations presented in this work used resources of the National Energy Research Scientific Computing Center, a U.S. Department of Energy Office of Science User Facility located at Lawrence Berkeley National Laboratory, operated under Contract No.~DE-AC02-05CH11231. 

\section{Author contributions}
J.-X.L. conceived the idea of the project. J.Z. fabricated the sample and performed transport experiments. J.Z., L.I.M., and J.-X.L. analyzed the data. H.Y. and Y.Wang performed theoretical analysis. Y.Wu characterized the rhombohedral stacking of graphene. K.W. and T.T. provided the hBN crystals. J.Z., Y.Wang, and J.-X.L. wrote the manuscript with input from all other authors. 

\section{Competing interests}
The authors declare no competing interests.

\bibliography{Lin_ref_202601}

\end{document}


\author{Jin Zhao}
\affiliation{Department of Physics, Emory University, Atlanta, GA 30322, USA}
\author{Lauren I. Massaro}
\affiliation{Department of Physics, Emory University, Atlanta, GA 30322, USA}
\author{Haoran Yan}
\affiliation{Department of Chemistry, Emory University, Atlanta, GA 30322, USA}
\author{Yudong Wu}
\affiliation{Department of Physics, Emory University, Atlanta, GA 30322, USA}
\author{Kenji Watanabe}
\affiliation{Research Center for Electronic and Optical Materials, National Institute for Materials Science, 1-1 Namiki, Tsukuba 305-0044, Japan}
\author{Takashi Taniguchi}
\affiliation{Research Center for Materials Nanoarchitectonics, National Institute for Materials Science, 1-1 Namiki, Tsukuba 305-0044, Japan}
\author{Yao Wang}
\affiliation{Department of Chemistry, Emory University, Atlanta, GA 30322, USA}
\author{Jiang-Xiazi Lin}
\affiliation{Department of Physics, Emory University, Atlanta, GA 30322, USA}
\email{jiangxiazi.lin@emory.edu}
\date{\today}

\begin{widetext}
\setcounter{page}{1}
\title{Supplementary materials for:\\ Doping-hysteretic anisotropy in rhombohedral graphene}
\maketitle
\vspace{10pt}

\noindent\textbf{This PDF file includes:}
\vspace{-1.6cm}

\tableofcontents
\vspace{2mm}

\renewcommand{\vec}[1]{\boldsymbol{#1}}

\def\theequation{S\arabic{equation}}
\renewcommand{\thefigure}{S\arabic{figure}}
\titleformat{\section}{\normalfont\fontsize{11pt}{12pt}\bfseries\centering}{Supplementary Section \thesection: }{0em}{}
\setcounter{figure}{0}
\setcounter{equation}{0}

\newpage

\section{Sample preparation}

\textbf{Rhombohedral domain characterization.} To distinguish the Bernal and the rhombohedral stacking domains in the multilayer graphene, we first use the scanning Kelvin probe microscopy (SKPM) to map the surface of the flake. SKPM is an electrical mode of the atomic force microscopy (AFM). It is sensitive to the local surface potential of the sample and can  distinguish regions with different graphene stacking orders\,\cite{yu2021imaging}. Fig.\,\ref{figS_device}a shows the SKPM image of the targeted graphene flake. The brighter region indicates a potential rhombohedral stacking domain.
Next we use Raman spectroscopy with a 632.8\,nm excitation laser to confirm the stacking order in different domains. Fig.\,\ref{figS_device}b shows the Raman intensity of the 2D peak at two representative positions in each domain. The intensity distribution within the 2D peak confirms that the brighter/darker region in SKPM image corresponds to the rhombohedral/Bernal stacking domain\,\cite{lui2011imaging}. We repeat the measurement at several positions in each region and the results are consistent. After identifying the rhombohedral domain, we use the piezoresponse force microscopy mode of the AFM to isolate the rhombohedral domain from the rest of the flake to preserve its stacking order. Fig.\,\ref{figS_device}c shows the after-cut optical image of the same area of the flake as that in panel a.

\textbf{Thickness characterization.} The number of layers of the graphene flake is carefully measured with the tapping mode of the AFM.  Fig.\,\ref{figS_device}d shows the step height along the black line in panel c. The 2\,nm thickness roughly indicates a hexalayer flake. Additionally, the low temperature resistance map in the $n-D$ phase space (Fig.\,1 in main text) and the Chern insulator state (Fig.\,3 in main text and Fig.\,\ref{figS_Chern}) both confirm the number of layers to be six, which is consistent with the AFM result.

\textbf{Device fabrication.} The isolated rhombohedral piece is then encapsulated to form a der Waals heterostructure using the standard dry transfer technique followed by standard clean room fabrication processes, described in reference\,\cite{Lei.13} and in the Methods section in the main text. The finished device is shown in  Fig.\,\ref{figS_device}e. The inset shows a schematic of the sunflower-shaped sample. To define the in-plane angle of the source-drain current flow, we assign the $\theta=0$ baseline as the horizontal direction pointing to the left with respect to this picture, and define that $\theta$ increases counterclockwise.

\begin{figure*}
\includegraphics[width=0.9\linewidth]{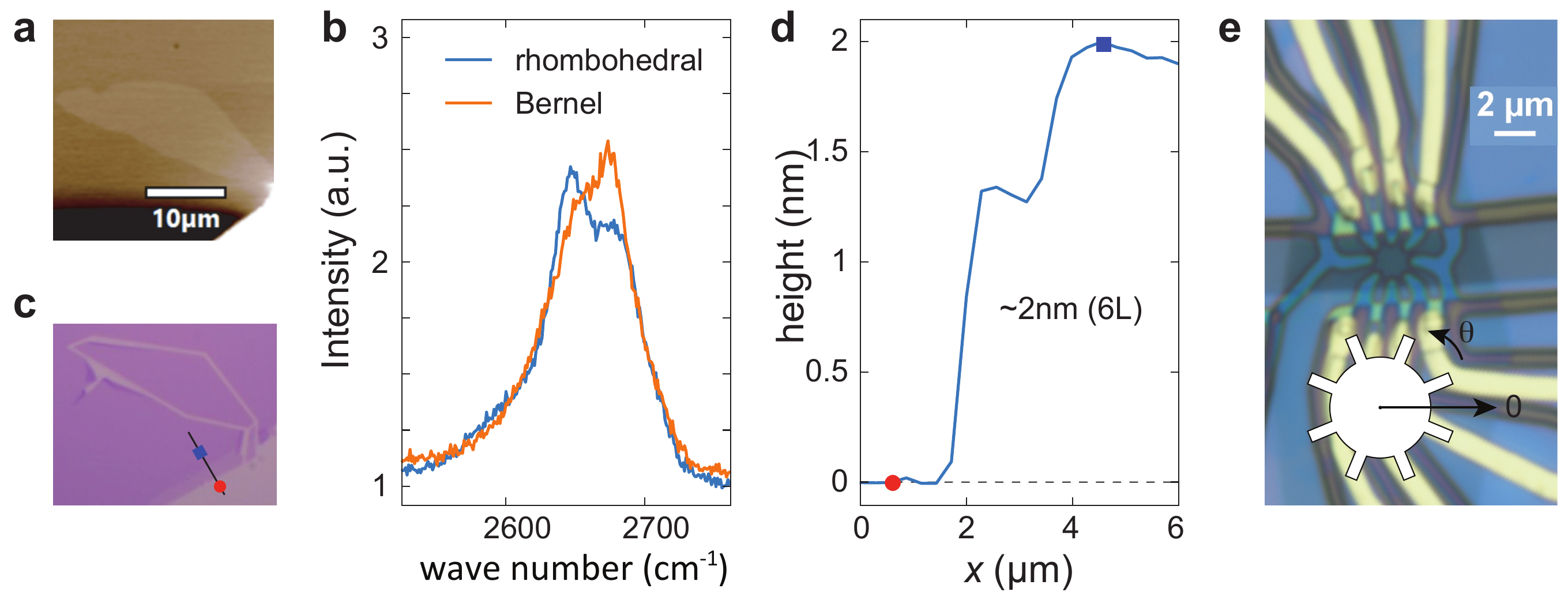}\vspace{-3mm}
\caption{\label{figS_device} \textbf{Graphene characterization and device geometry.} \textbf{a}, Kelvin probe microscopy image of the graphene flake used in this device. \textbf{b}, Raman spectrum measured in the Bernal and the rhombohedral domains. \textbf{c}, optical microscope image of the same area as that in \textbf{a}, taken after AFM cutting. \textbf{d}, Step height along the black line in \textbf{c} measured by AFM. \textbf{e} Finished device, with the angle of current flow $\theta$ defined as indicated.}
\end{figure*} 

\section{Analysis of angle-resolved  resistance}

In this section, we provide a systematic analysis of the angle-dependent resistance used in the main text to separate the intrinsic electronic anisotropy from the extrinsic geometric anisotropy. 

\subsection*{Normalization of the $\theta=0$ and $\theta=\pi/2$ data}

A small asymmetry is unavoidable in the device geometry defined by lithography and etching, so the measured resistance can exhibit an angular dependence even when the underlying electronic state is isotropic. This is evident in the \rxx\ data of Fig.~\ref{figS_norm_loop}a at $n=-1.5$\,\nunit\ outside the DHA phase, where all four traces (the two sweep directions and two current directions) should coincide. We attribute the difference in \rxx\ between $\theta=0$ and $\theta=\pi/2$ at $n=-1.5$\,\nunit\ and $D=-139$\,\Dunit\ to this extrinsic geometric effect, for which the ratio between these two values yields $R_0/R_{\pi/2}=2.13$. Since the geometric asymmetry affects \rxx\ by a ratio roughly proportional to the geometric dimensions of the channel, and is assumed to be  independent of doping, displacement field, magnetic field, and temperature, we can isolate the intrinsic physics from this extrinsic geometric effect by multiplying the curves measured at $\theta=\pi/2$ by a constant factor $c=2.13$, while leaving the $\theta=0$ data unchanged. As shown in Fig.~\ref{figS_norm_loop}b, this normalization eliminates the geometric asymmetry between the $\theta=0$ and $\theta=\pi/2$ directions and restores the expected isotropic response in the non-hysteretic regime. This normalized plot is used in Fig.~1f of the main text. The same geometric factor is also incorporated into the definition of the anisotropy index $\alpha$ used in Figs.~1--3 of the main text.

\begin{figure*}[!t]
\includegraphics[width=0.8\linewidth]{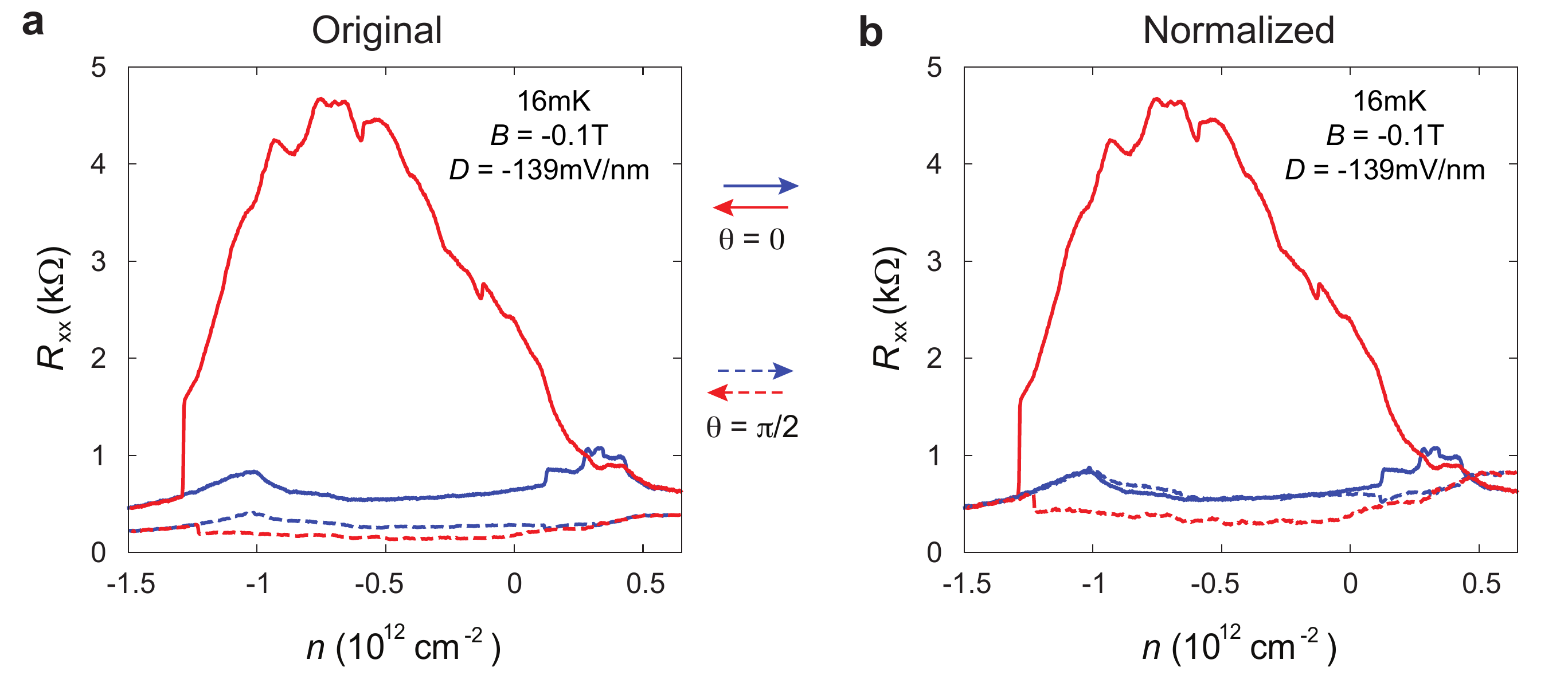}\vspace{-4mm}
\caption{\label{figS_norm_loop}\textbf{Normalization of doping hysteresis loops at two orthogonal angles.} \textbf{a}, Measured doping hysteresis loops before normalization. \textbf{b}, Normalized doping hysteresis loops. All data are taken at 16\,mK with $D=-139$\,\Dunit\ and a small field $B_\perp=-0.1$\,T. In both panels, solid lines denote $\theta=0$, dashed lines denote $\theta=\pi/2$, and the forward and backward sweeps are shown in blue and red, respectively. 
}
\end{figure*} 

In Fig.~\ref{figS_norm_nD}, we provide the raw \rxx\ data during forward and backward sweeps in the $n$-$D$ plane for both measurement directions, $\theta=0$ and $\theta=\pi/2$. Figures~\ref{figS_norm_nD}a,b show the data measured at $\theta=0$ (the same data as Figs.~1c and 1d of the main text). Figures~\ref{figS_norm_nD}c,d show the corresponding \rxx\ maps measured at $\theta=\pi/2$, which are not presented explicitly in the main text. As discussed above, these two measurement directions are affected differently by the extrinsic geometric asymmetry of the device. Consequently, with the same color scale, the overall color of Figs.~\ref{figS_norm_nD}c,d is noticeably deeper than that in Figs.~\ref{figS_norm_nD}a,b, and the two data sets should not be compared directly before applying the geometric correction.

To quantify the two defining signatures of the DHA order, namely the doping hysteresis and the transport anisotropy, we use the hysteresis index $\delta_0$ and the anisotropy index $\alpha$, which were introduced in the main text and are repeated here:
\begin{equation}\label{eq:defOfIndices}
\delta_0\equiv \frac{R_{xx,0}^{n\downarrow}-R_{xx,0}^{n\uparrow}}{1600\,\Omega}\,,\qquad\text{and}\qquad
    \alpha\equiv\frac{R_{xx,0}^{n\downarrow}-cR_{xx,\pi/2}^{n\downarrow}}{R_{xx,0}^{n\downarrow}+cR_{xx,\pi/2}^{n\downarrow}}\,.
\end{equation}
Here, the geometric factor $c$ is included in the definition of $\alpha$ to remove the extrinsic asymmetry described above. The resulting distributions of $\delta_0$ and $\alpha$ in the $n$-$D$ plane are shown in Figs.~\ref{figS_norm_nD}e and f. These two indices are then used to extract the phase boundaries presented in Fig.~1i of the main text, defined by $\delta_0 > 0.5$ and $\alpha > 0.5$ for the hysteresis region and the anisotropy region, respectively.

\begin{figure*}[!t]
\includegraphics[width=0.9\linewidth]{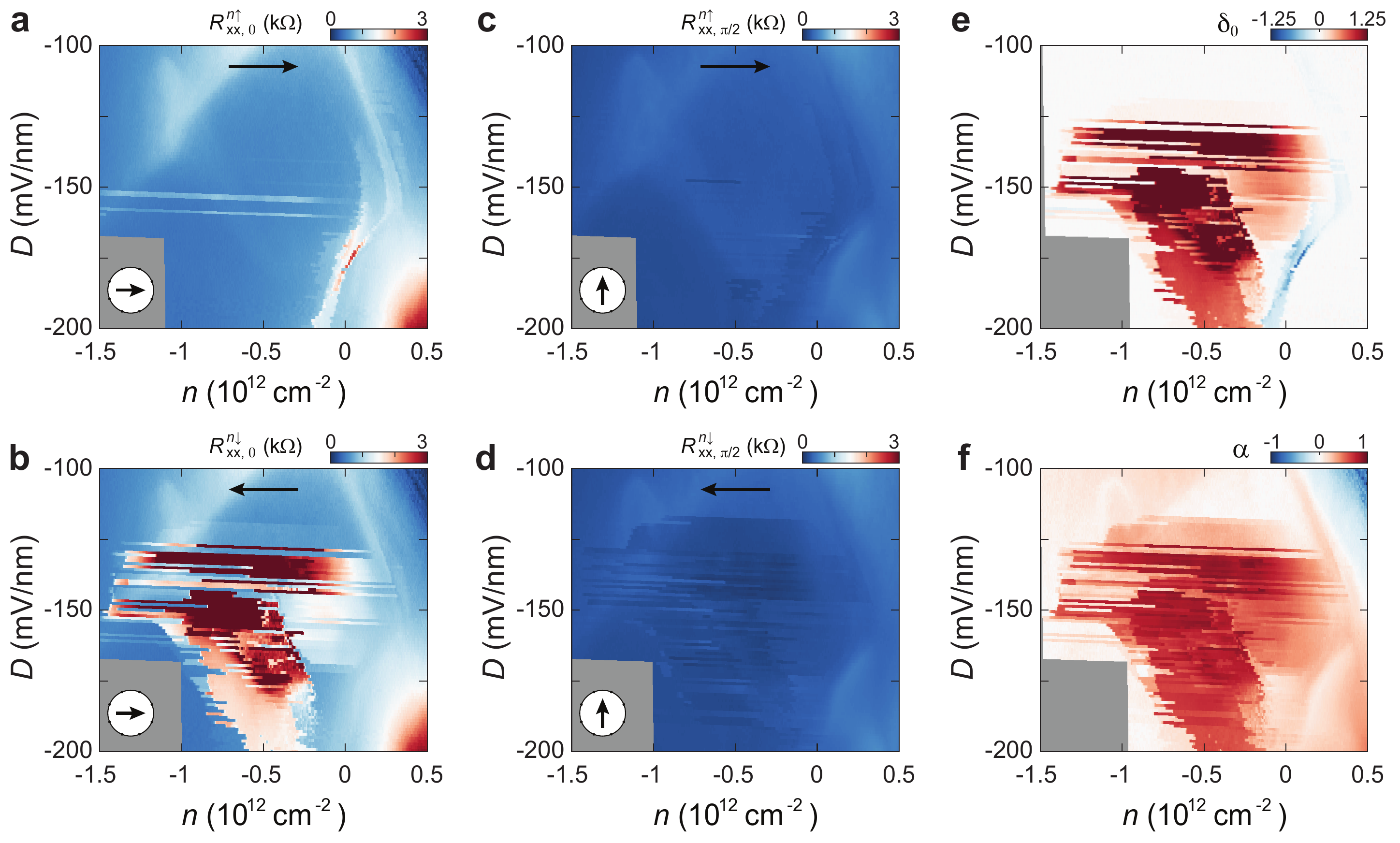}\vspace{-3mm}
\caption{\label{figS_norm_nD} \textbf{Raw data for the \rxx\ in the $n$-$D$ space.} \textbf{a},\textbf{b}, \rxx\ measured over the $n$-$D$ plane during the forward sweep (\textbf{a}) and backward sweep (\textbf{b}) at $\theta=0$. \textbf{c},\textbf{d}, \rxx\ maps measured at $\theta=\pi/2$ during the forward sweep (\textbf{c}) and backward sweep (\textbf{d}), shown without applying the geometric normalization factor $c$. \textbf{e},\textbf{f}, Distributions of the hysteresis index $\delta_0$ (\textbf{e}) and anisotropy index $\alpha$ (\textbf{f}) calculated using Eq.~\eqref{eq:defOfIndices}. All data are measured at 16\,mK with $B_\perp=50$\,mT. }
\end{figure*} 

We perform the same analysis to obtain the magnetic-field dependence discussed in Fig.~2 of the main text. The raw resistance maps in the $n$-$B$ plane are shown in Figs.~\ref{figS_norm_nB}a--d for forward and backward doping sweeps measured along the two perpendicular transport directions, $\theta=0$ and $\theta=\pi/2$. As in Fig.~\ref{figS_norm_nD}, the raw data from these two directions differ by an overall scaling factor caused by the extrinsic geometric asymmetry of the device, which is reflected in their noticeably different background colors. The hysteresis index $\delta_0$ is extracted directly from the raw data in Figs.~\ref{figS_norm_nB}a and b without additional postprocessing, as shown in Fig.~2d of the main text and replotted in Fig.~\ref{figS_norm_nB}e. For the anisotropy analysis, we normalize the $\theta=\pi/2$ data using the same geometric factor $c=2.13$ introduced above. This yields the distribution of the anisotropy index $\alpha$, shown in Fig.~2e of the main text and replotted in Fig.~\ref{figS_norm_nB}f. 

\begin{figure*}[!t]
\includegraphics[width=0.8\linewidth]{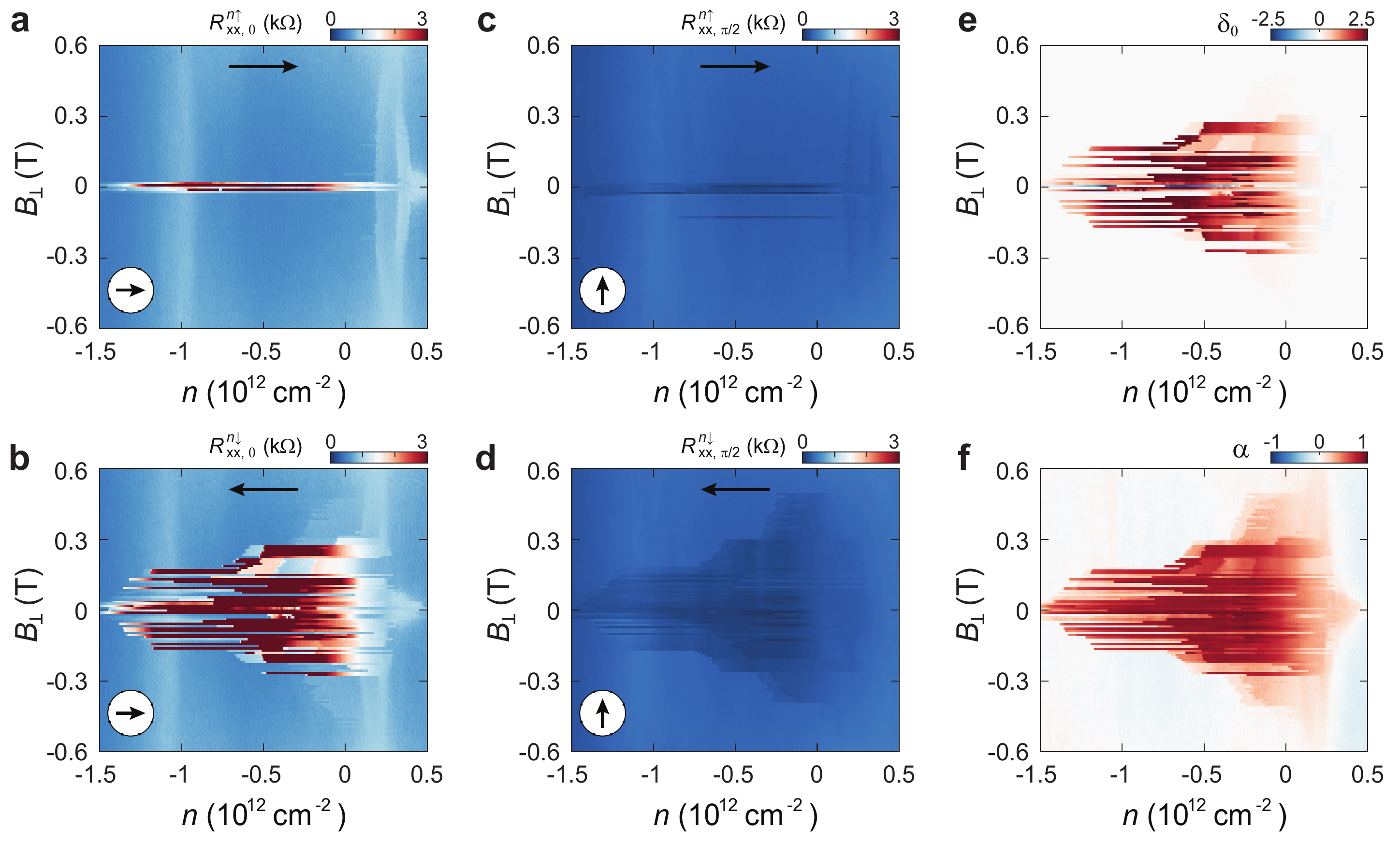}\vspace{-3mm} 
\caption{\label{figS_norm_nB}\textbf{Raw data for the \rxx\ in the $n$-$B$ space.} \textbf{a},\textbf{b}, \rxx\ measured over the $n$-$B$ plane during the forward sweep (\textbf{a}) and backward sweep (\textbf{b}) at $\theta=0$. \textbf{c},\textbf{d}, \rxx\ maps measured at $\theta=\pi/2$ during the forward sweep (\textbf{c}) and backward sweep (\textbf{d}), shown without applying the geometric normalization factor $c$. \textbf{e},\textbf{f}, Distributions of the hysteresis index $\delta_0$ (\textbf{e}) and anisotropy index $\alpha$ (\textbf{f}) calculated using Eq.~\eqref{eq:defOfIndices}. All data are measured at 16\,mK with $D=-139$\,\Dunit. 
}
\end{figure*} 

\subsection*{Normalization of the full angular dependent data}

\begin{figure*}[!t]
\includegraphics[width=0.8\linewidth]{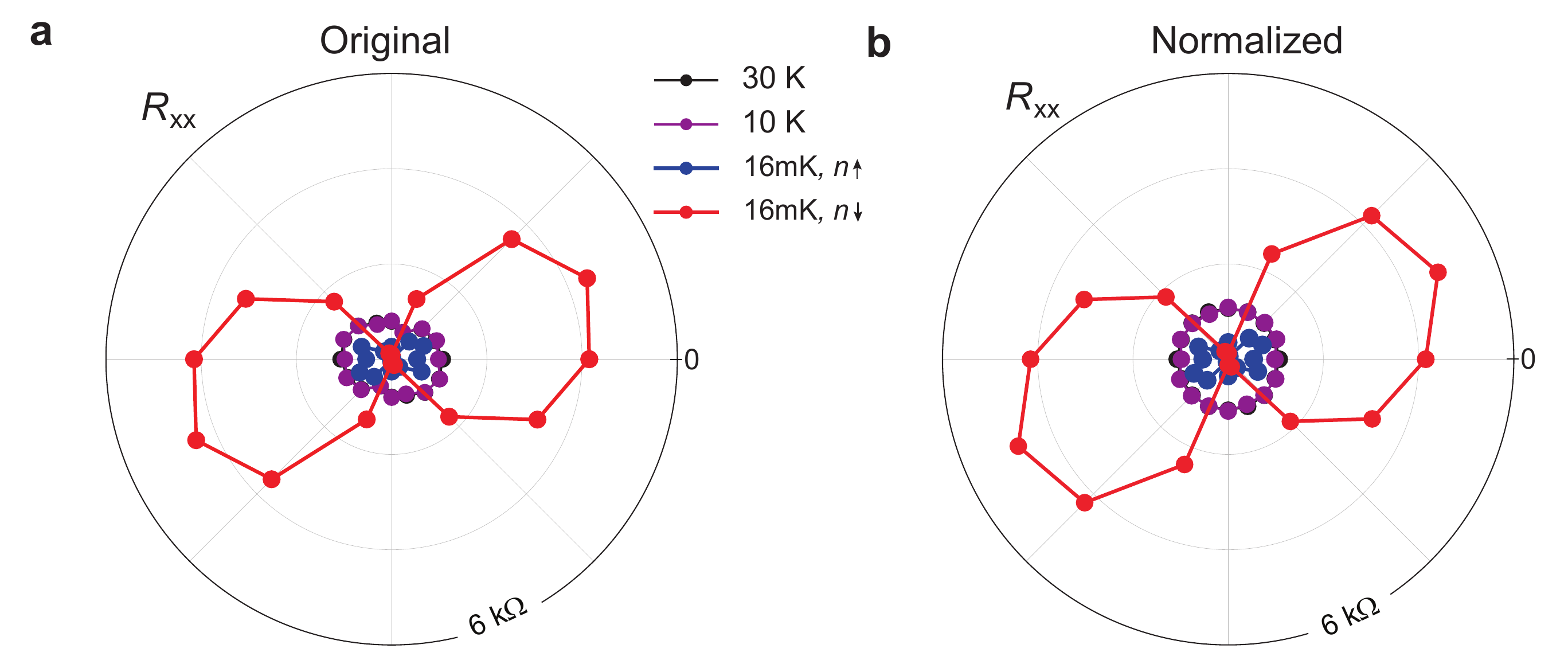}\vspace{-5mm}
\caption{\label{figS_norm_flower} \textbf{Normalization of the full angular dependence of longitudinal resistance.} \textbf{a}, Raw data of \rxx\ measured at $n=-0.36$\,\nunit, $D=-139$\,\Dunit, and at various temperatures. The blue and red 16\,mK data are taken during forward and backward doping sweeps, respectively. \textbf{b}, Same set of data as in (\textbf{a}) normalized with the 30\,K data.}
\end{figure*} 

To normalize the full angle-dependent \rxx\ data shown in Fig.\,1g and 1h of the main text, we follow the same argument that the extrinsic geometric asymmetry affects the measured \rxx\ by constant angle-dependent ratios. Figure \ref{figS_norm_flower}a shows the raw full angle-dependent \rxx\ data taken at various temperatures. At this doping and displacement field ($n=-0.36$\,\nunit, $D=-139$\,\Dunit), the DHA state vanishes at $T>8$\,K, as shown in Fig.\,2c in the main text. Therefore, the angle-dependent \rxx\ data at 10\,K and 30\,K should not contain any intrinsic spontaneous rotational-symmetry breaking of the electronic state and is a good calibration of the extrinsic geometric asymmetry. We use the 30\,K angle-dependent ratio to normalize the 10\,K and 16\,mK data as: $R_T(\theta)_\textrm{,normalized}=R_T(\theta)_\textrm{,raw}\times(R_{30K}(0)_\textrm{,raw}/R_{30K}(\theta)_\textrm{,raw})$. The normalized data are shown in Fig.~\ref{figS_norm_flower}b and are used in Fig.\,1g and 1h of the main text. By this normalization definition, the 30\,K angular dependence is normalized to become a perfect circle. The fact that the normalized 10\,K data (purple) appears roughly isotropic and mostly overlaps with the 30\,K data confirms that the angular asymmetry in the raw data at 10\,K and 30\,K originates from the same extrinsic geometric effect, which is temperature-independent. We can therefore safely assume that this geometric ratio is constant down to 16\,mK. Accordingly, the 16\,mK data normalized by the same ratios (blue and red) reflect the intrinsic rotational-symmetry breaking of the electronic state. Comparing the raw data (Fig.~\ref{figS_norm_flower}a) and the normalized data (Fig.~\ref{figS_norm_flower}b) at 16\,mK, the extreme anisotropy observed during the backward doping sweep (red) remains similarly prominent with or without the normalization. This shows that the geometric asymmetry is no more than a minor effect compared to the spontaneously broken rotational symmetry in the DHA state.

No normalization is applied to the full angle-dependent \rxx\ in Fig.~4d of the main text, which displays the absolute angular anisotropy.

\subsection*{Relation between the angular dependence of \rxx\ and \rxy.}

\begin{figure*}[!b]
\includegraphics[width=0.6\linewidth]{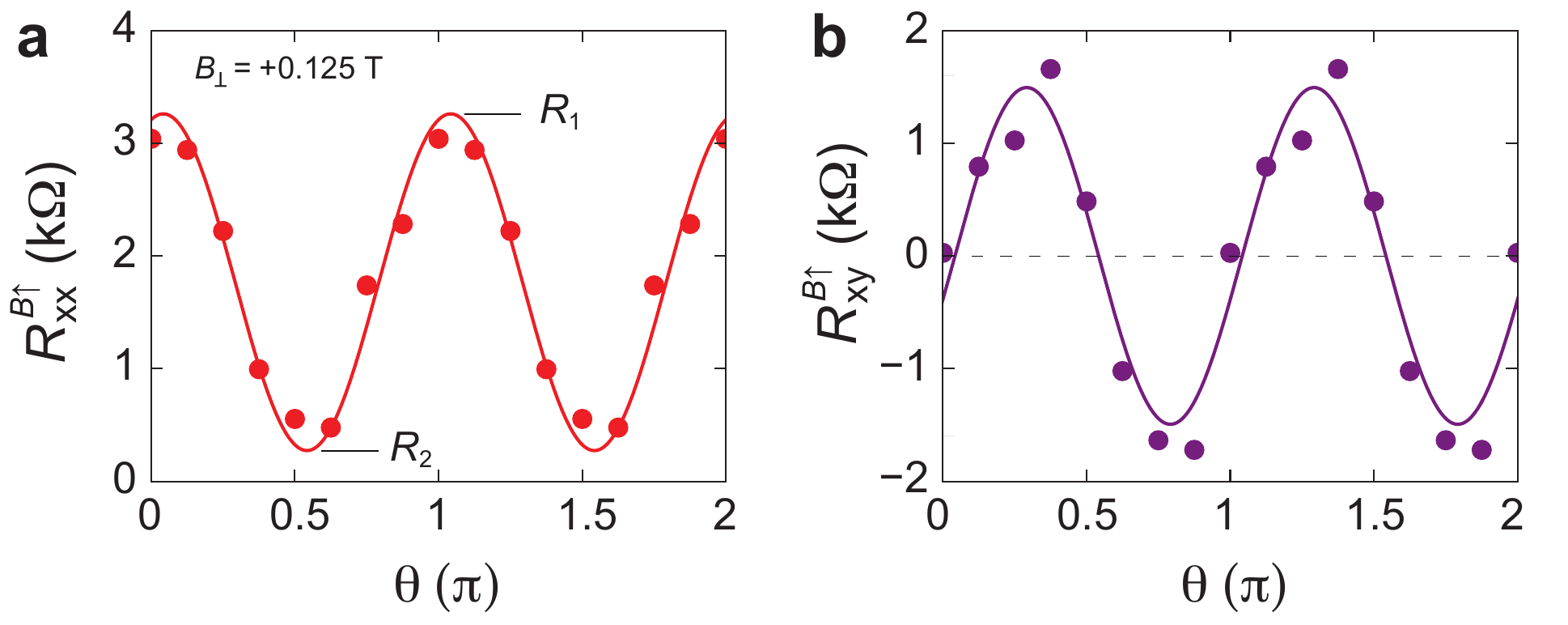}\vspace{-5mm}
\caption{\label{figS_angularfit} \textbf{Angular dependence of longitudinal and transverse resistance in the anisotropic phase.} \textbf{a}, Angular dependence of the longitudinal resistance $R_{xx,\theta}$. \textbf{b}, Angular dependence of the transverse resistance $R_{xy,\theta}$. The data are measured at $B_\perp=0.125$\,T with $n=-0.41$\nunit, $D=-81$\,\Dunit, and $T=2.5$\,K, where the system is in the re-entered anisotropic state identified in Fig.~4d of the main text. }
\end{figure*} 

To clarify the relation between the longitudinal and transverse transport channels in the rotational-symmetry-broken state, we analyze the resistance as a function of the current-flow direction $\theta$. In such an anisotropic phase, the angular dependences of $R_{xx,\theta}$ and $R_{xy,\theta}$ are not independent, but are both determined by the same anisotropic conductivity tensor. They take the forms
\begin{equation}\label{eq:angularfitxx}
    R_{xx,\theta}=\frac{(R_1-R_2)\cos[2(\theta-\theta_0)]+(R_1+R_2)}{2}\,,
\end{equation}
and
\begin{equation}\label{eq:angularfitxy}
    R_{xy,\theta}=\frac{(R_1-R_2)\sin[2(\theta-\theta_0)]}{2}\,.
\end{equation}
Here, $R_1$ and $R_2$ are the principal resistance values along the two orthogonal principal axes of the tensor, and $\theta_0$ gives the spatial orientation of the principal axis.

We validate this framework by carrying out a simultaneous three-parameter sinusoidal fit, using Eqs.~\eqref{eq:angularfitxx} and \eqref{eq:angularfitxy}, to the transport data of the re-entered anisotropic state in Fig.~4d of the main text. As shown in Fig.~\ref{figS_angularfit}, the measured angular profiles of both $R_{xx,\theta}$ and $R_{xy,\theta}$ are consistently captured by the same model. This agreement indicates that the observed anisotropy arises from a well-defined macroscopic tensor response, rather than from random microscopic inhomogeneity, and therefore supports the conclusion that the sample is highly homogeneous. At the same time, the fit clarifies the origin of the finite $R_{xy,\theta}$ signal at specific angles: it is simply the geometric projection of the anisotropic conductivity tensor and does not imply an intrinsic magnetic contribution or a genuine Hall response.

\section{Hysteresis triggered by the VHS}

\begin{figure*}[!b]
\includegraphics[width=0.7\linewidth]{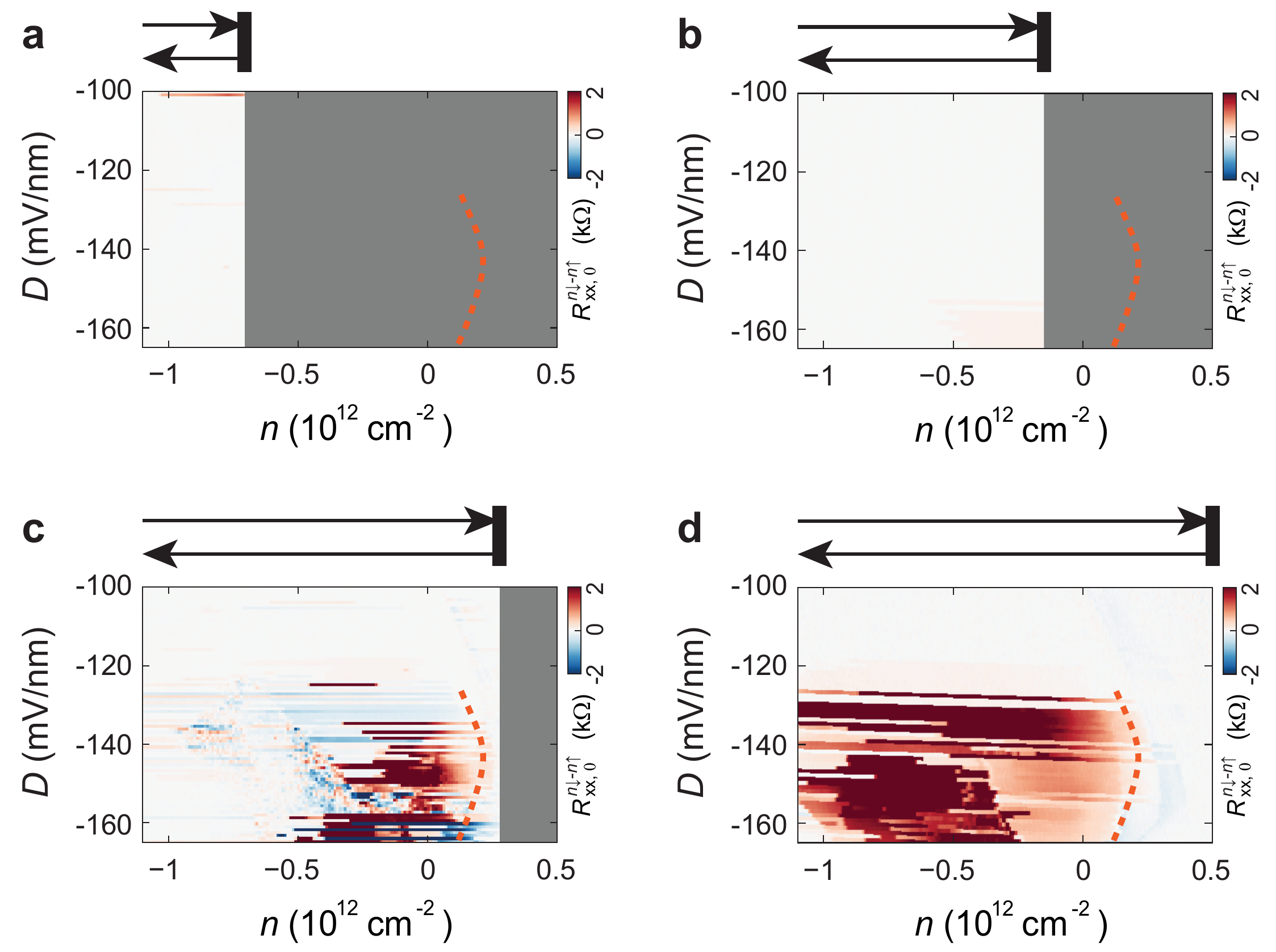}\vspace{-3mm}
\caption{\label{figS_notcrossingVHS} \textbf{Doping hysteresis triggered by the VHS.} Difference in \rxx\ between the forward and backward doping sweeps, with the doping reversal point at $n=-0.71$\nunit\ (\textbf{a}), $n=-0.15$\nunit\ (\textbf{b}), $n=0.28$\nunit\ (\textbf{c}), and $n=0.5$\nunit\ (\textbf{d}). The dashed curve in each panel marks the position of the VHS. On top of each panel, the vertical bar at the right end of the arrows marks the reversal point of the doping sweeps. Gray areas in the maps are beyond the reversal point.}
\end{figure*} 

In this section, we systematically examine the role of the VHS in triggering the doping hysteresis reported in the main text. To isolate this effect, we vary the reversal point of the doping sweeps and plot the difference in \rxx\ between the forward and backward sweeps in Fig.~\ref{figS_notcrossingVHS}. We group these measurements into two types. In the first type (panels a and b), the doping sweep reverses before reaching the VHS, whose position is identified from the \rxy\ map in Fig.~1 of the main text. Under this condition, hysteresis is absent for all displacement fields. In the second type (panels c and d), doping sweeps forward and crosses the VHS before reversing. In these tests, the difference between $R_{xx,0}^{n\uparrow}$ and $R_{xx,0}^{n\downarrow}$ begins to rise precisely near the VHS. This hysteresis is consistently observed between $D=-125$\,\Dunit\ and $-165$\,\Dunit, and its onset remains closely tied to the VHS, although its amplitude evolves within the hysteretic regime (see detailed explanations in Supplementary Sec.~\ref{SIsec:theory:dopingHyst}). This contrast demonstrates that the VHS is the key feature that triggers the hidden DHA order discussed in the main text.

\section{Temperature dependence of the longitudinal resistance}

\begin{figure*}[!b]
\includegraphics[width=0.8\linewidth]{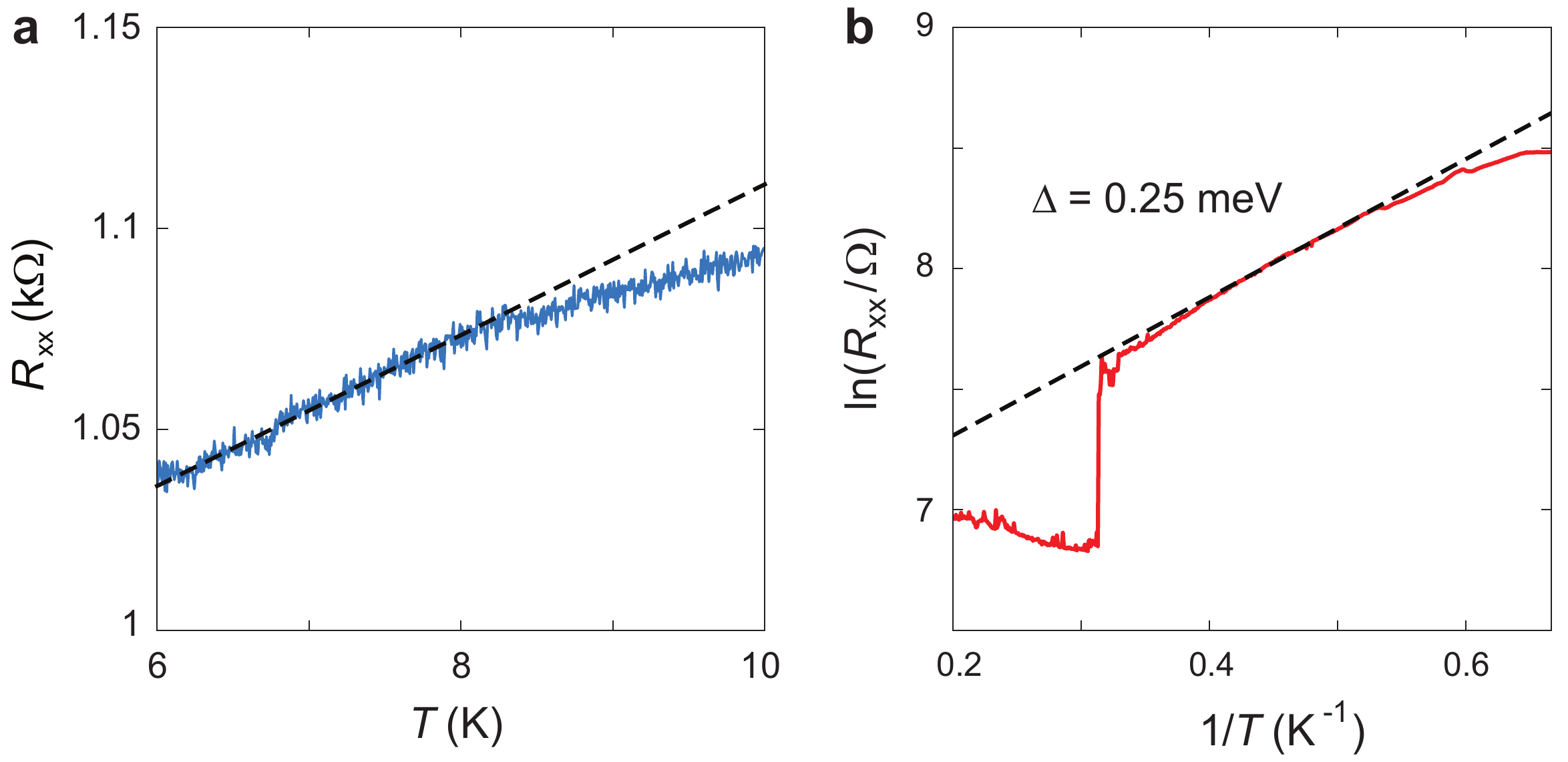}\vspace{-4mm}
\caption{\label{figS_RT}\textbf{Temperature dependence of resistance.} \textbf{a}, Longitudinal resistance \rxx\ as a function of temperature in the region above the DHA transition temperature. The dashed line denotes a linear fit to the \rxx\ data between 6--8\,K, yielding a slope of 18.8\,$\Omega$/K. \textbf{b}, Arrhenius plot of the temperature dependence of \rxx\ in the DHA ordered region. The resistance is measured along $\theta=0$ during the backward doping sweep, reflecting the transport response of the DHA state. Data in both \textbf{a} and \textbf{b} are measured at $n=-0.41$\nunit\ and $D=-139$\,\Dunit.
}
\end{figure*}

A common consequence of strong electron-phonon coupling is an approximately linear-in-temperature resistance above the relevant Bloch--Gr\"uneisen scale. In a Drude picture, this occurs because \rxx\ is proportional to the average phonon occupation when scattering is dominated by phonons. For temperatures satisfying $k_BT\gg \hbar\omega_{\rm ph}$, the phonon occupation is approximately $\langle n_{\rm ph} \rangle \approx k_BT/\hbar \omega_{\rm ph}$, where $\omega_{\rm ph}$ denotes the characteristic phonon frequency. Linear-in-temperature resistance has indeed been reported in several two-dimensional systems\,\cite{Polshyn2019phonon, chu2022temperature, boschi2025phason}.

Here, we track the temperature dependence of the resistance both below and above the critical temperature of the DHA order. As shown in Fig.~\ref{figS_RT}a, the resistance above the critical temperature, where the distinction between forward and backward sweeps disappears, displays an approximately linear temperature dependence until $T=8$\,K. Because the relevant lattice modes in our tentatively proposed mechanism, discussed in Supplementary Sec.~\ref{SIsec:model}, are low-energy acoustic phonons, this linear-$R$-$T$ behavior is qualitatively consistent with an electron-phonon-driven transport regime. In this sense, the observed linear resistance provides supporting, although not decisive, evidence for our picture.

A notable feature of our data is that the linear scaling terminates already at $T\sim8$\,K for this doping and displacement field, instead of extending to much higher temperatures. We speculate that this crossover may be related to the strong lattice anharmonicity introduced in the phenomenological model of Supplementary Sec.~\ref{SIsec:model}, which is introduced to explain the doping hysteresis. Once the temperature reaches the energy scale associated with the higher-order terms of the lattice potential, the harmonic approximation breaks down and the lattice excitations can no longer be treated as independent phonons. Their effective statistics are then modified by the anharmonic terms. In particular, our model requires a positive anharmonic coefficient $\gamma$ in order to support the metastable lattice state (see Ref.~\onlinecite{yan2026anharmonic} for details). This positive higher-order term implies an effective repulsion among higher-energy lattice excitations, which suppresses their occupation as the temperature grows. The resulting deviation from harmonic behavior provides a possible phenomenological explanation for the sublinear temperature dependence observed in Fig.~\ref{figS_RT}a.

We emphasize, however, that this transport evidence should be interpreted with caution. In low-dimensional materials and device-based measurements, the temperature dependence of resistance can be affected by additional uncertainties and extrinsic effects. In particular, the present data do not allow us to exclude alternative mechanisms such as Planckian scattering. We therefore regard the linear temperature dependence only as suggestive, rather than definitive, evidence in support of our interpretation and the phenomenological model of the DHA order, as a limitation of transport-only measurements. More direct experimental measurements will be necessary to test this interpretation conclusively.

We further analyze the temperature dependence of \rxx\ in the DHA-ordered state below the critical temperature in order to estimate the strength of the order. In the narrow temperature range from 0.35\,K$^{-1}$ to 0.55\,K$^{-1}$ the resistance displays clear thermally activated behavior. A linear fit of $\ln(R_{xx})$ against $1/T$ in this temperature range yields an activation energy of 0.25\,meV (Fig.~\ref{figS_RT}b). This energy scale provides a quantitative estimate of the strength of the electronic order.

\section{Critical annealing of the DHA order}

We examine the stability of the observed DHA order against increasing applied current, or equivalently, against an in-plane electric field. As shown in Fig.~\ref{figS_current}a, measured at $B_\perp=50$\,mT, the doping hysteresis is clearly visible at relatively low current, consistent with the behavior reported in the main text. (Here, the blue region with $R_{xx,0}^{n\downarrow}-R_{xx,0}^{n\uparrow}<0$ corresponds to the hysteresis above the VHS, discussed in Supplementary Sec.~\ref{sec:edoped}.) As the current is increased, the magnitude of the hysteresis stays at the same order over an extended range, while the corresponding doping interval gradually shrinks. This indicates that the DHA order is intrinsically robust against moderate external driving. Once the current reaches about 30--35\,nA, however, the hysteresis collapses abruptly: even when the system is tuned to the VHS, the DHA can no longer be resolved within the experimental sensitivity. A natural interpretation is that the sufficiently strong in-plane electric field allows carriers to tunnel across the gap associated with the DHA order, thereby erasing its transport signature.

\begin{figure*}[!b]
\includegraphics[width=0.6\linewidth]{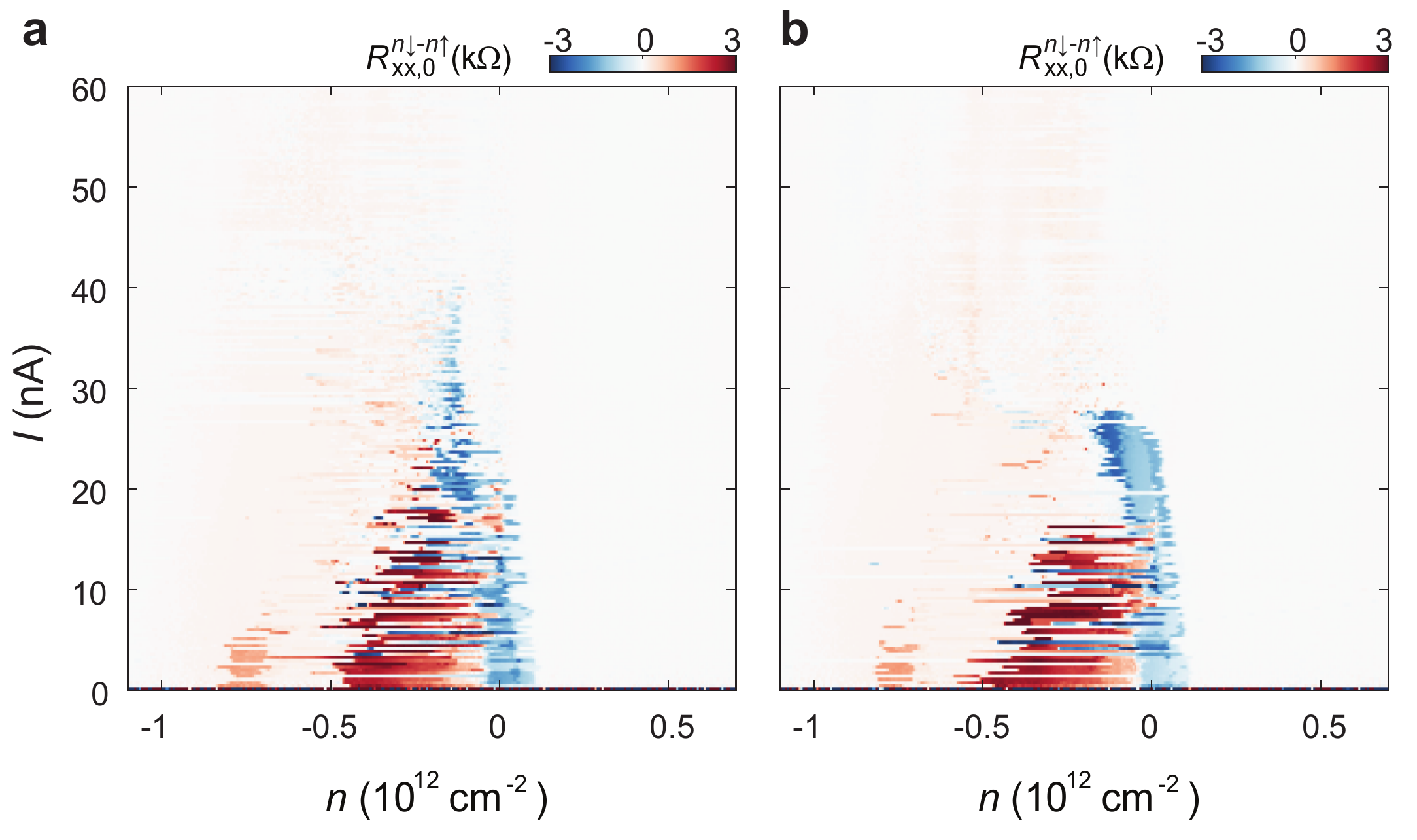}\vspace{-6mm}
\caption{\label{figS_current}\textbf{Current annealing of doping hysteresis.} \textbf{a} Resistance difference between forward and backward doping sweeps, as a function of doping $n$ and the low-frequency current amplitude $I$, measured under $D=-173$\Dunit\ and a small magnetic field $B_\perp =+50$\,mT to suppress fluctuations. \textbf{b} Same measurement as in \textbf{a}, repeated at the opposite magnetic field $B_\perp=-50$\,mT. 
}
\end{figure*} 

To further verify that this behavior, we repeat the same measurement after reversing the out-of-plane magnetic field. Figure \ref{figS_current}b shows the data obtained at $B_\perp=-50$\,mT, which reproduce the same evolution observed at $B_\perp=50$\,mT in Fig.~\ref{figS_current}a. The nearly identical current dependence and critical current for the two field directions further indicate that the DHA order carries negligible magnetic polarizations.

A key observation is that this suppression is fully reversible. In repeated measurements after returning to the small-current regime, both the anisotropy and the doping hysteresis recover immediately. This reversibility strongly disfavors an interpretation based on irreversible domain inhomogeneity, and instead supports the conclusion that the DHA is an intrinsic electronic order that spontaneously develops near the VHS.

\section{Characterization of the Chern insulating state}

\begin{figure*}[!b]
\includegraphics[width=0.9\linewidth]{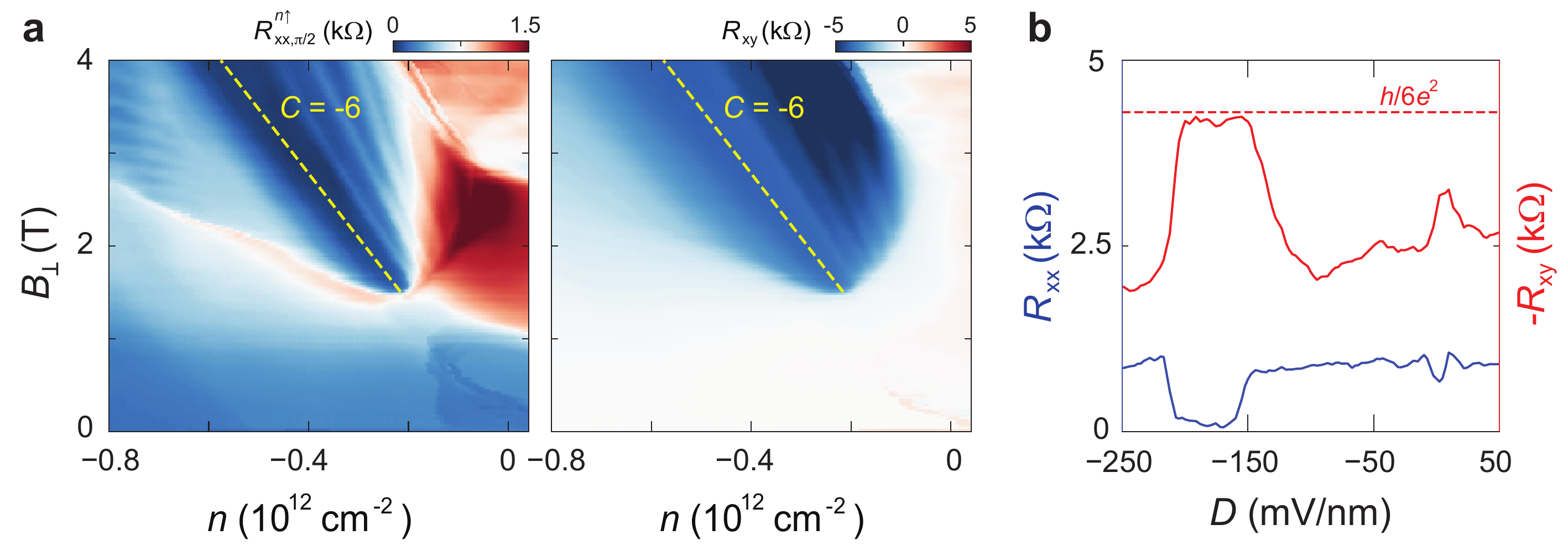}\vspace{-3mm}
\caption{\label{figS_Chern}\textbf{Chern insulating state induced by strong magnetic field.} \textbf{a}, \rxx\ and \rxy\ measured with current flowing along $\theta=\pi/2$ during the forward doping sweep, measured with $D=-173$\,\Dunit\ at $T=16$\,mK. The \rxx\ (\rxy) data is symmetrized (antisymmetryzed) at positive and negative fields. \textbf{b} Displacement-field dependence of the symmetrized \rxx\ (blue) and antisymmetrized \rxy\ (red) at $B_\perp=\pm3.5$\,T, $n=-0.38$\nunit, and $T=1.5$\,K, showing a quantized plateau at $h/6e^2$.
}
\end{figure*}

As discussed in Fig.~3 of the main text, applying a sufficiently strong out-of-plane magnetic field, $B_\perp>1.5$\,T, suppresses the DHA order and drives the system into an incompressible Chern insulating state. Here we analyze this phase in more detail. 

Figure \ref{figS_Chern}a shows the longitudinal and transverse resistance as a function of $n$ and $B_\perp$ at $D=-173$\,\Dunit\ (the \rxx\ map is a duplicate of Fig.\,3c in the main text).  We trace the minima of \rxx\ and the quantized value of \rxy\ , which follow a well-defined linear trajectory as the magnetic field increases, marked by the yellow dashed lines. This linear evolution allows us to extract the corresponding Chern number through the St\v{r}eda relation,
\begin{equation}\label{eq:Chern}
\mathcal{C} = \frac{h}{e} \left( \frac{\partial n}{\partial B_{\perp}} \right),
\end{equation}
Using this relation, the fitted slope gives $\mathcal{C} = -6$. The clean Landau fan diagram also indicates that the sample is highly homogeneous and not primarily governed by domain impurities.

We further confirm this result by chasing the evolution of this Chern state along the displacement $D$ (Fig.~\ref{figS_Chern}b). The plateau in \rxy\ is approximately quantized at $h/6e^2$, consistent with both the slope of the Chern branch and the six-layer thickness measured by AFM.

\section{Phenomenological model with phonon anharmonicity}\label{SIsec:model}

To account for the experimentally observed doping-hysteretic anisotropy, we introduce a phenomenological model whose parameters are motivated by microscopic calculations. This model captures most of the key observations discussed in the main text. Detailed derivations and a more extended discussion of the theoretical framework are given in Ref.~\onlinecite{yan2026anharmonic}.

To describe the electronic structure of RMG, we adopt a Slater--Koster-based tight-binding model\,\cite{fang2015ab,koshino2018maximally,miao2023truncated, vafek2023continuum}. The non-interacting Hamiltonian takes the form
\begin{equation}\label{eq:nonintHam}
\mathcal{H}_0=\sum_{l,m,\alpha,\sigma}\sum_{l',m',\alpha'}t(\mathbf{r}_{lm\alpha}-\mathbf{r}_{l'm'\alpha'})\, c^\dagger_{lm\alpha\sigma}c_{l'm'\alpha'\sigma},
\end{equation}
where $c^\dagger_{lm\alpha\sigma}$ ($c_{lm\alpha\sigma}$) creates (annihilates) an electron with spin $\sigma=\uparrow$ or $\downarrow$ at the $\alpha$-th sublattice site of the $m$-th unit cell in the $l$-th layer. The hopping amplitude between two sites separated by $\mathbf{r}$ is approximated by
\begin{align}
   t(\mathbf{r}) = V_{pp\pi}(r)\left(1-\frac{z^2}{r^2}\right) + V_{pp\sigma}(r)\frac{z^2}{r^2}, 
\end{align}
with $z$ the out-of-plane component of $\mathbf{r}$ and $r = |\mathbf{r}|$. The distance-dependent $\pi$- and $\sigma$-type hopping integrals are taken from the functional form given in Ref.~\,\onlinecite{herzogarbeitman2024moire}. To incorporate the experimentally relevant displacement field, we add a layer-dependent onsite potential,
\begin{align}\label{eq:nonintHamDfield}
\mathcal{H}_D = \sum_{l,m,\alpha,\sigma} \frac{|e| d_0 D}{\epsilon_r} \left(l - \frac{n-1}{2}\right) c^\dagger_{lm\alpha \sigma} c_{lm\alpha \sigma},
\end{align}
where $D$ denotes the displacement field, $d_0$ is the interlayer spacing for the $n$-layer system, and $\epsilon_r$ is the dielectric constant. This term introduces a tunable gap at the CNP.

To connect directly with our experimental observations, we focus here on rhombohedral six-layer graphene under a finite displacement field $D=-140$\,\Dunit, consistent with data presented in most of the figures in the main text. In this regime, a gap opens and the top valence band develops a Mexican-hat-like dispersion together with Fermi-surface pockets (see the inset of Fig.~\ref{figS:theoryHyst}a)\,\cite{wolf2024magnetism, parramartinez2025nematic}. The resulting flat valence band produces a VHS near the CNP (highlighted in yellow in Fig.\,\ref{figS:theoryHyst}), in agreement with experiment. Our theoretical hypothesis is that the enhanced DOS near this VHS drives a strong electronic ordering instability. In Ref.~\onlinecite{yan2026anharmonic}, we specifically analyzed the instability of a stripe CDW order generated by Fermi-surface nesting. Following that analysis, we adopt the stripe framework here as a concrete way to quantify the anisotropic electronic order, while noting that the same formalism can also describe other candidate orders, such as spin-density-wave or valley-stripe states. Within this framework, the static charge susceptibility is evaluated using the generalized Lindhard formalism,
\begin{align}\label{eq:susceptibility}
\chi({\mathbf{q}}) =
\sum_{\mathbf{k},n,n',\sigma}
|\left\langle u_{n',\mathbf k+\mathbf q,\sigma} \middle| u_{n,\mathbf k,\sigma}\right\rangle|^2
\frac{f(\epsilon_{n',\mathbf{k}})-f(\epsilon_{n,\mathbf{k}+{\mathbf{q}}})}
{\epsilon_{n,\mathbf{k}+{\mathbf{q}}}-\epsilon_{n',\mathbf{k}}+i\eta},
\end{align}
where $n$ and $n'$ label band indices, $f(\epsilon)$ is the Fermi--Dirac distribution function, and $\eta$ is a small \textit{ad hoc} broadening parameter introduced to regularize the susceptibility. The form factor $\left\langle u_{n',\mathbf k+\mathbf q,\sigma} \middle| u_{n,\mathbf k,\sigma}\right\rangle$ describes the overlap between eigenstates in the corresponding bands and captures the nontrivial quantum-geometric effects present in RMG\,\cite{parramartinez2025band, jahin2026enhanced}. 

Based on the susceptibility, we formulate an effective Ginzburg--Landau description of the experimentally observed DHA order. The electronic free energy is written as\,\cite{yan2026anharmonic}
\begin{align}\label{eq:electronFreeEnergy}
\mathcal{F}_{\rm ele}[\psi_{\mathbf{q}}] =
a(T,n)\abs{\psi_{\mathbf{q}}}^2 + b\abs{\psi_{\mathbf{q}}}^4, \qquad\text{with}\qquad a(T,n) = \frac12\left[\frac{1}{V_{\mathbf{q}}} - \chi_{\mathbf{q}}(T,n)\right],
\end{align}
where $V_{\mathbf{q}}$ denotes the effective electronic interaction at momentum $\mathbf{q}$.

To account for the experimentally observed hysteresis extending to dopings far away from VHS (see details in Sec.\ref{SIsec:theory:dopingHyst}), we further introduce a coupled lattice degree of freedom. In RMG, we find that the lattice degrees of freedom are unstable and exhibit strong anharmonicity-induced metastable structures, as shown by first-principles simulations\,\cite{yan2026anharmonic}. At the phenomenological level, we retain the lowest-order anharmonic expansion of the lattice potential with metastable states, which yields the sixth-order lattice free energy
\begin{align}\label{eq:latticePotential}
\mathcal{F}_{\rm lat}[X_{\mathbf{q}}] =
\alpha \abs{X_{\mathbf{q}}}^2 + \beta \abs{X_{\mathbf{q}}}^4 + \gamma \abs{X_{\mathbf{q}}}^6 ,
\end{align}
where $X_{\mathbf{q}}$ denotes the lattice distortion. The coefficients $\alpha$, $\beta$, and $\gamma$ are treated as phenomenological parameters\,\cite{yan2026anharmonic}. The entire RMG system is then described by the coupled two-order-parameter free energy $\mathcal{F}[\psi_{\mathbf{q}}, X_{\mathbf{-q}}]=\mathcal{F}_{\rm ele}+\mathcal{F}_{\rm lat} + \lambda_{\mathbf{q}} \psi_{\mathbf{q}} X_{-\mathbf{q}}$. As doping, temperature, and magnetic field are varied, the resulting evolution of the free-energy landscape controls the evolution of the physical states, which occupy metastable local minima of $\mathcal{F}[\psi_{\mathbf{q}}, X_{\mathbf{-q}}]$. The adiabatic connection among these metastable states provides a unified explanation for the experimentally observed phenomena discussed in the following two sections.

\begin{figure} [!b]
\centering 
\includegraphics[width=0.7\linewidth]{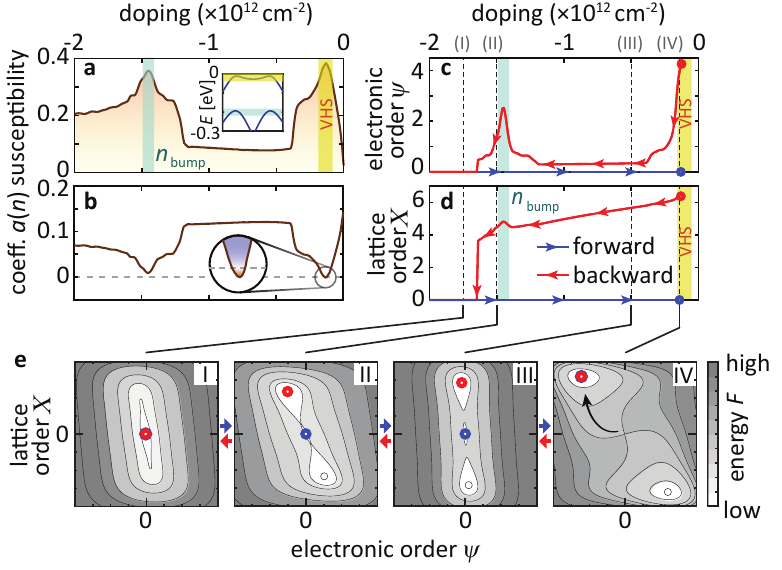}\vspace{-4mm}
\caption{
\textbf{Doping hysteresis generated by the phenomenological model.} \textbf{a}, Doping dependence of the electronic susceptibility $\chi_{\mathbf{q}}$ at $T=6.4$\,K. The inset shows the corresponding low-energy band structure of rhombohedral hexalayer graphene. \textbf{b}, Corresponding doping dependence of the quadratic coefficient $a(T,n)$; the inset highlights its sign flip near the VHS. \textbf{c}, \textbf{d}, Forward (blue) and backward (red) doping sweeps of the electronic order (\textbf{c}) and the lattice order (\textbf{d}), showing the hysteresis. The VHS and $n_{\rm bump}$ are marked by shaded regions throughout these panels. \textbf{e}, Free-energy landscapes of the coupled electronic-lattice model, $F[\psi_{\mathbf{q}},X_{\mathbf{-q}}]$, at four representative doping values indicated by gray arrows in panel \textbf{c}. Blue and red circles mark the corresponding states during the forward and backward doping sweeps, respectively.
}
\label{figS:theoryHyst} 
\end{figure}

\section{Theoretical explanation for the doping hysteresis}\label{SIsec:theory:dopingHyst}
In this section, we employ the phenomenological model introduced in the Supplementary Sec.~\ref{SIsec:model} to explain the doping hysteresis and anisotropy observed in our experiments, which primarily correspond to Figs.~1 and 2 of the main text.

As in a standard second-order phase transition, the formation of the electronic order $\psi_{\mathbf{q}}$ is controlled by the sign of the coefficient $a(T,n)$ in Eq.~\eqref{eq:electronFreeEnergy} and manifests as a large \rxx\ along a specific direction. This coefficient is set by the competition between the interaction scale and the susceptibility $\chi_{\mathbf{q}}(T,n)$. As shown in Fig.~\ref{figS:theoryHyst}a, the VHS produces a strong enhancement of the susceptibility $\chi_{\mathbf{q}}$. Once this enhancement is sufficiently large, it overcomes the Coulomb-interaction cost $1/V_\mathbf{q}$ and drives the quadratic coefficient $a(T,n)$ negative (Fig.~\ref{figS:theoryHyst}b), thereby stabilizing a finite electronic order parameter $\psi_\mathbf{q}$ at the nesting wavevector $\mathbf{q}$. This instability is further reinforced by the Fermi-surface nesting between the triangular pockets near the VHS, as analyzed in Ref.~\onlinecite{yan2026anharmonic}. 

This VHS-triggered stripe order naturally explains the onset behavior observed in experiment. Along the forward doping sweep toward the CNP (blue line in Fig.~\ref{figS:theoryHyst}c), the system remains metallic, with only a small $R_{xx}$, until the doping reaches the vicinity of the VHS. There, the electronic order $\psi_{\mathbf{q}}$ develops spontaneously and drives the system into a unidirectional stripe phase, producing a large anisotropy with $R_{xx,0}\gg R_{xx,\pi/2}$ that is consistent with experiments. Through the  electron-phonon coupling, this electronic transition simultaneously generates a finite lattice distortion $X_{-\mathbf{q}}$, as shown in Fig.~\ref{figS:theoryHyst}d. 

The same process can be understood most clearly by analyzing the coupled two-order-parameter free-energy landscape, which depends on doping but is independent of the doping sweep direction. Figure \ref{figS:theoryHyst}e shows the free-energy landscapes at four representative doping values I to IV corresponding to the gray arrows in panel c, and the red and blue circles mark the corresponding states during the forward and backward doping sweeps, respectively. During the forward sweep from doping I to doping III, the system follows the blue dots and remains trapped in the high-symmetry minimum, with both order parameters vanishing. As the doping approaches the VHS (doping IV), this high-symmetry minimum is converted into a saddle point by the spontaneous symmetry breaking associated with the stripe instability. The state therefore becomes unstable and abruptly collapses into one of the two symmetry-broken minima, shown by the red dot. This discontinuous jump between local minima is the free-energy manifestation of the first-order phase transition.

When the system is tuned away from the VHS during the backward sweep, the electronic susceptibility rapidly decreases and the coefficient $a(T,n)$ becomes positive again. In a purely electronic picture, this would favor relaxation back to the symmetric state. Here, however, the coupled electron-lattice system does not retrace the forward path. Instead, it remains trapped in the symmetry-broken local minimum of the free-energy landscape over a broad doping range, marked by the red dots. The reason is the lattice anharmonicity introduced in Eq.~\eqref{eq:latticePotential}: the low-symmetry metastable minima of the lattice sector act as a memory of the ordered phase and lock the coupled state even after the electronic instability alone would no longer sustain it. This locking effect appears as the red branches of the electronic and lattice order parameters in Figs.~\ref{figS:theoryHyst}c and d.

As the system moves from doping III back to doping II, the electronic and lattice order parameters remain on the same symmetry-broken branch, although their magnitudes change quantitatively as the shape of the free-energy landscape evolves with doping. Throughout this regime, the electronic order remains finite, which corresponds experimentally to a large $R_{xx}$ and persistent anisotropy. Only when the doping is reduced all the way to doping I ($n = -1.75 \times 10^{12}\,\mathrm{cm}^{-2}$) does the lattice potential undergo a transition in which the low-symmetry metastable minima disappear. At that point, both order parameters collapse back to zero\,\cite{yan2026anharmonic}. In this way, the full backward-sweep evolution naturally reproduces the doping hysteresis observed in Fig.~1 of the main text.

A closer examination of the hysteresis reveals additional structure that helps connect the theory more directly to the experimental observations. As shown in Fig.~\ref{figS:theoryHyst}a, the VHS produces the strongest enhancement of the susceptibility $\chi_{\mathbf{q}}$, but the latter does not simply decay as the doping moves away from the VHS. Instead, it develops a secondary enhancement at a doping level labeled $n_{\rm bump}$, which corresponds to the top of the second band. Although this enhancement is still not strong enough to trigger stripe order by itself, since $a(T,n)$ remains positive (Fig.~\ref{figS:theoryHyst}b), it nevertheless modifies the coupled free-energy landscape $\mathcal{F}[\psi_{\mathbf{q}}, X_{\mathbf{-q}}]$ in an important way.

For doping values between the VHS and $n_{\rm bump}$, such as doping III ($n = -1.5 \times 10^{12}\,\mathrm{cm}^{-2}$ in our simulation), the broken-symmetry state is sustained mainly by the local minima of the lattice potential, while the free-energy landscape remains only weakly tilted along the $\psi$ direction. Thus, in this regime, the induced electronic order remains small. By contrast, once the doping is tuned close to $n_{\rm bump}$, the coefficient $a(T,n)$ approaches zero again, and the landscape becomes much more strongly tilted toward the diagonal directions. The lattice distortion can then imprint itself much more efficiently onto the electronic sector. The hysteresis of $\psi_{\mathbf{q}}$ is therefore non-monotonic as a function of doping. Instead, it develops a pronounced maximum near the top of the second band, where the secondary enhancement of $\chi$ makes the metastable lattice order most effective in generating an electronic response. This mechanism provides a natural explanation for the experimental observation that, during the backward sweep, \rxx\ keeps increasing after the doping has already been tuned far away from the VHS and peaks at around $n=-0.75$\nunit\ (see the solid red curve in Fig.\,1f of the main text).

\section{Theoretical explanation for the magnetic suppression}\label{SISec:magneticField}

The stripe order described in Supplementary Sec.~\ref{SIsec:model} is stabilized by the combined effects of Fermi-surface nesting and the enhanced DOS near the VHS. This immediately explains why the observed anisotropic state is highly sensitive to spin-valley polarizations. In this section, we employ the same model to explain the magnetic-field-induced suppression observed in our experiments, which primarily corresponds to Fig.~2 of the main text.

\begin{figure} [!b]
\centering 
\includegraphics[width=16cm]{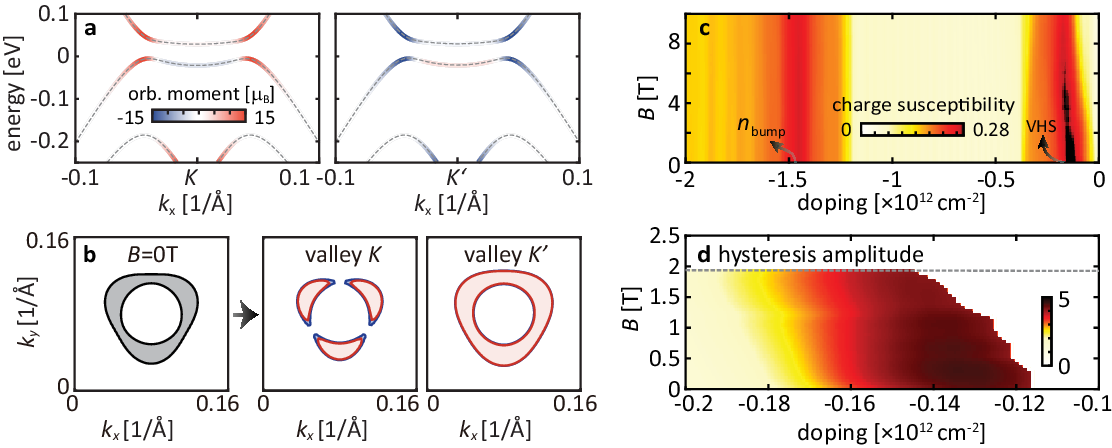} \vspace{-3mm}
\caption{\textbf{Magnetic-field influence on electronic structure and hysteresis.} \textbf{a}, Orbital magnetic moments of the flat bands in the two valleys. \textbf{b}, Fermi surfaces near the VHS ($n = -0.12 \times 10^{12}\,\mathrm{cm}^{-2}$) in zero magnetic field (left) and under an applied field of $B_\perp=5$\,T. Red and blue denote the two spin components. \textbf{c} Real part of the electronic susceptibility, $\mathrm{Re}(\chi)$, as a function of doping and magnetic field at $T=6.4$\,K. \textbf{d} Electronic hysteresis amplitude $|\psi_{\mathrm{fwd}}-\psi_{\mathrm{bwd}}|$ as a function of doping and magnetic field in the vicinity of the VHS.
}
\label{{figS:theoryFermiSurf}} 
\end{figure}

In rhombohedral graphene, the low-energy bands carry strong quantum-geometric effects, so an out-of-plane magnetic field $B_\perp$ modifies the electronic structure through both the spin Zeeman term and a sizable orbital response. Without any in-plane component, the field-induced energy shift is
\begin{equation}
\Delta E_{n \sigma \tau}(\mathbf{k}) = - m_{n\tau}^{z}(\mathbf{k}) B_{\perp} + g  S_\sigma  \mu_B B_{\perp}\,,
\end{equation}
where $m_{n\tau}^{z}(\mathbf{k})$ is the orbital magnetic moment for the $n$-th band\,\cite{resta06om,xiao06prlberry}, $\tau=\pm$ labels the valleys, and $S_{\uparrow/\downarrow}=\pm1/2$ labels the spin. Figure \ref{{figS:theoryFermiSurf}}a shows that, for the low-energy bands of rhombohedral hexalayer graphene near $K$ and $K'$, the orbital magnetic-moment contribution to $\Delta E$ is much larger than the spin-Zeeman contribution. Because time-reversal symmetry requires $m_{n,+}^{z}(\mathbf{k})=-m_{n,-}^{z}(-\mathbf{k})$, the orbital Zeeman coupling shifts the two valleys in opposite directions. This shift splits the DOS into two reduced peaks and lowers the maximum DOS available near the VHS. At the same time, the relative displacement of the valley-resolved Fermi surfaces weakens the original nesting condition (Fig.~\ref{{figS:theoryFermiSurf}}b), which further suppresses the stripe instability. 

These effects can be quantified by evaluating the electronic susceptibility $\chi_{\mathbf{q}}(n)$ under a finite $B_\perp$ field. As shown in Fig.~\ref{{figS:theoryFermiSurf}}c, the susceptibility is suppressed throughout the low-doping regime once $B_\perp$ is applied. This suppression is especially strong near the VHS, where both the orbital magnetic moments and the Fermi-surface nesting are most pronounced. The reduction of susceptibility is mirrored by the stripe instability: once $\chi_{\mathbf{q}}$ falls below the threshold $1/V_{\mathbf{q}}$, the quadratic coefficient $a(T,n)$ in Eq.~\eqref{eq:electronFreeEnergy} becomes positive. Therefore, the system can no longer spontaneously break symmetry to establish stripe order, even when the doping remains close to the VHS. As a result, above a critical magnetic field the DHA disappears, as shown in Fig.~\ref{{figS:theoryFermiSurf}}d, in agreement with the experimental observations in the main text. We note, however, that the phenomenological model gives a critical field of $B_{\rm crit}=1.8$\,T, which is likely too large. Because magnetic interactions and many-body effects are not included explicitly in the present model, which is not designed for quantitative interpretations, the field scale for suppressing the DHA is expected to be overestimated in this specific model. 

This model provides a quantitative connection between multiple observables measured in our experiments. Because the transition occurs between valley-polarized and valley-unpolarized states, comparing the experimentally determined critical magnetic field with the thermal activation energy provides an estimate of the orbital magnetic moment associated with the low-energy electronic states relevant to the isospin-symmetry-broken phase. Taking the measurements at $D=-139$\,\Dunit\ and $n=-0.41$\nunit\ as an example, which are discussed primarily in Fig.~2 of the main text, the critical field for this transition is approximately $0.3-0.4$\,T, while the extracted thermal activation energy is approximately $\Delta=0.25$\,meV. Comparing these two energy scales yields an average orbital magnetic moment of approximately $\Delta/B_\perp\sim 11-15\,\mu_B$, where $\mu_B$ denotes the Bohr magneton. This estimate is consistent with recent nano-SQUID measurements in rhombohederal graphenes with 6 to 13 layers\,\cite{sheekey2026visualizing}.

\section{Reproducibility of the collapsing end of the hysteresis}

For the doping-induced hysteresis of the DHA order shown in Figs.~1--3 of the main text, the onset of the hysteresis is always tied to the VHS and is highly reproducible across sweeps performed at different temperatures and magnetic fields. In contrast, the termination of the hysteresis on the high hole-doping side varies noticeably from sweep to sweep, which gives rise to the fuzzy boundaries in Figs.~1 and 2 of the main text. This fuzziness does not represent an intrinsic dependence on temperature or magnetic field. Instead, it points to an instability of the sample at the collapsing end of the hysteresis.

\begin{figure} [!b]
\centering 
\includegraphics[width=8cm]{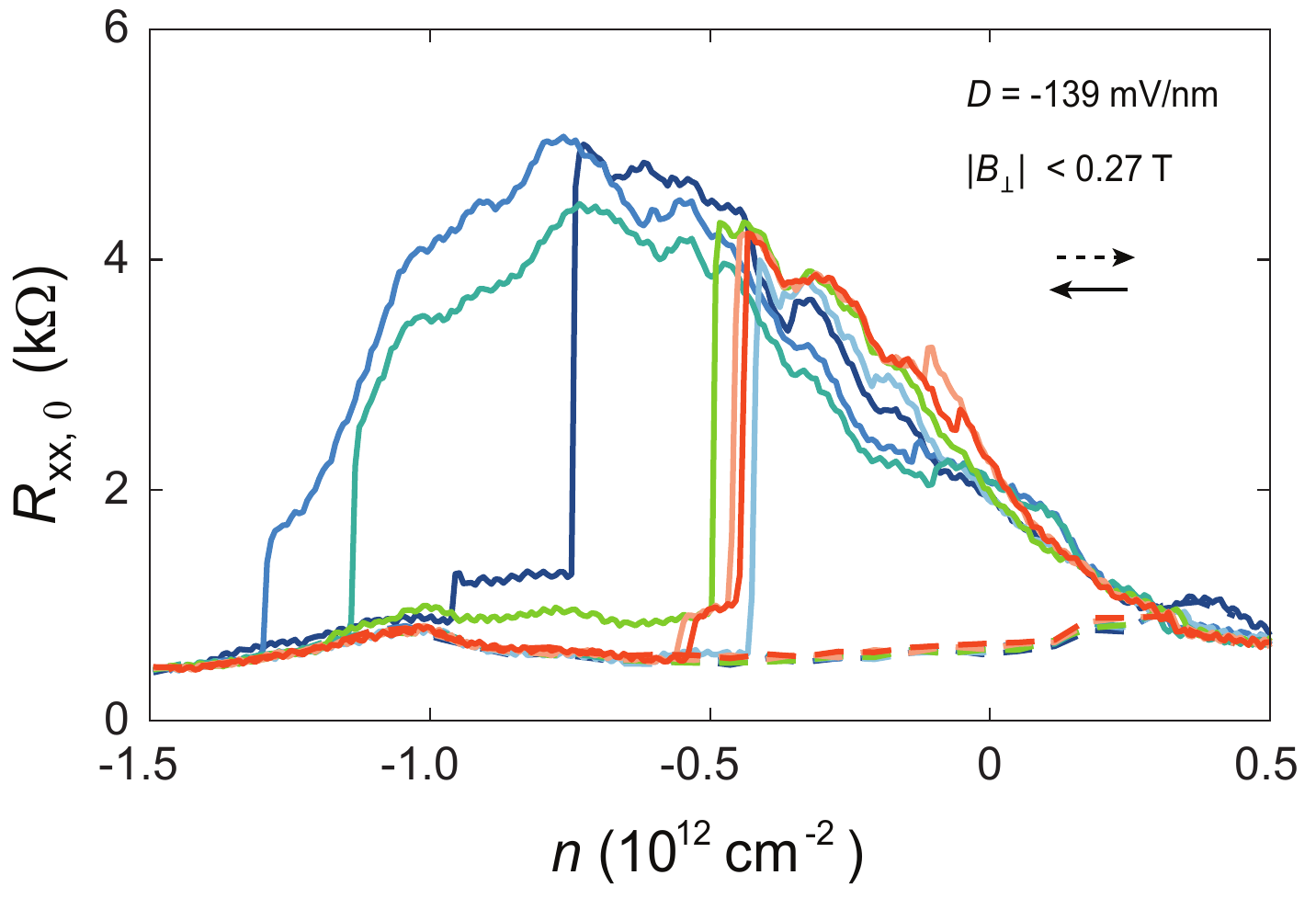} \vspace{-3mm}
\caption{\textbf{Instability of the collapsing end of the hysteresis.} Measured \rxx\ hysteresis loops for forward (dashed) and backward (solid) sweeps at small magnetic fields in the range $|B_\perp|<0.27$\,T. Each field strength is represented by a different color. All data are collected at $T=16$\,mK and $D=-139$\,\Dunit.
}
\label{FigS_instability} 
\end{figure}

To clarify the origin of this collapse, we compare multiple doping hysteresis loops measured at 16\,mK within a narrow range of weak magnetic fields, as shown in Fig.~\ref{FigS_instability}. Near the VHS side, where the DHA is triggered, these loops almost overlap. This strong reproducibility indicates that the onset of the hysteresis is controlled deterministically by the electronic instability associated with the VHS. By contrast, on the high hole-doping side, their collapse differs substantially: near $n=-0.5\times10^{12}$\,cm$^{-2}$, several loops collapse abruptly into the low-resistance state, whereas the others decay more gradually and persist until $n=-1.2$\nunit. Similar variations are repeatedly observed at other temperatures and magnetic fields, although they are not explicitly shown here.

This distinct behavior can be understood naturally within the two-order phenomenological model introduced in Supplementary Sec.~\ref{SIsec:model}. In this framework, the onset of the hysteresis during the doping sweep is controlled by an electronic instability, whereas its termination during the backward sweep is governed by lattice anharmonicity\,\cite{yan2026anharmonic}. The two ends of the loop therefore originate from different microscopic mechanisms and need not exhibit the same degree of reproducibility. Near the VHS, the onset of the hysteresis is highly reproducible because it is determined by the electronic susceptibility, which is fixed by the electronic structure for a given doping and magnetic field. On the high-doping side far from the VHS, by contrast, the hysteresis terminates when the metastable low-symmetry minimum of the anharmonic lattice potential disappears, as illustrated by doping I of Fig.~\ref{figS:theoryHyst}c. Because this part of the physics is governed by lattice metastability, it is naturally more sensitive to local structural inhomogeneity and domain configuration.

\begin{figure} [!t]
\centering 
\includegraphics[width=16cm]{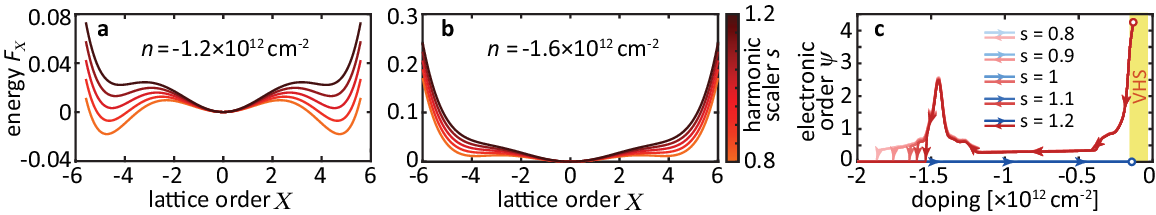} \vspace{-3mm}
\caption{\textbf{Impact of lattice-domain effects on the hysteresis in the phenomenological theory.} \textbf{a,b}, Lattice free-energy landscapes for different values of the scaling factor $s$, introduced here to mimic the effect of varying domain sizes, calculated with $n=-1.2$\nunit (\textbf{a}, far from the phase boundary) and $n=-1.6$\nunit (\textbf{b}, close to the phase boundary), respectively.  \textbf{c}, Variation of doping hysteresis for different scaling factor $s$.
}
\label{figS:erasingUncertaintyTheory} 
\end{figure}

To describe this effect phenomenologically, we introduce a scaling factor $s$ that rescales the quadratic coefficient of the lattice free energy in Eq.~\eqref{eq:latticePotential} through  $\alpha\rightarrow s\,\alpha$. In the context of the anharmonic potential, smaller $s$ effectively enhances the metastability of the low-symmetry minima and therefore mimics larger and more robust lattice domains (see Fig.~\ref{figS:erasingUncertaintyTheory}a). This rescaling does not change the absolute magnitude of the electronic order once the ordered state is preserved, as indicated by the overlapping backward sweeps between $n=-1.5$\nunit\ and the VHS in Fig.~\ref{figS:erasingUncertaintyTheory}c. Its effect appears primarily near the collapsing end of the hysteresis around $n=-1.6$\nunit\ (see Fig.~\ref{figS:erasingUncertaintyTheory}b): the electronic order survives to higher hole doping, and the first-order transition back to the high-symmetry state is delayed, as shown by the light-red backward sweeps in Fig.~\ref{figS:erasingUncertaintyTheory}c. Conversely, larger $s$, which corresponds to smaller effective lattice domains, weakens the metastable minimum and causes the coupled electronic-lattice order to relax earlier. In this way, the model qualitatively accounts for the experimental fluctuations at the collapsing end of the hysteresis, even though the parameter values are chosen phenomenologically and are not intended to reproduce the experimental doping scales exactly.

Alternatively, a secondary relaxation process determined by noise-induced escape or quantum tunneling may also contribute to the observed random termination of the hysteresis\,\cite{devoret1984resonant, devoret1985measurements}. We believe that this alternative explanation is less likely compared to the variation of the quadratic coefficient.

\section{Hysteresis above the van Hove singularity}\label{sec:edoped}

Although the main text in Figs.~1, 2, and 4 focuses on the hole-doped side, the DHA is not confined to the regime below the VHS. As already indicated in Fig.~3 of the main text, a related hysteretic response also appears above the VHS and even across the CNP, although this secondary loop is much weaker in both doping width and anisotropy amplitude. As shown in Fig.~\ref{figS_eside}a, during the forward sweep toward the electron-doped side, \rxx\ develops a bump as the Fermi level crosses the VHS near $-0.1$\nunit, whereas during the backward sweep \rxx\ remains comparatively low before the VHS is crossed. These two branches then connect continuously to the stronger hysteresis on the hole-doped side emphasized in the main text, where \rxx\ reaches a much larger value.

\begin{figure*}[!t]
\includegraphics[width=1\linewidth]{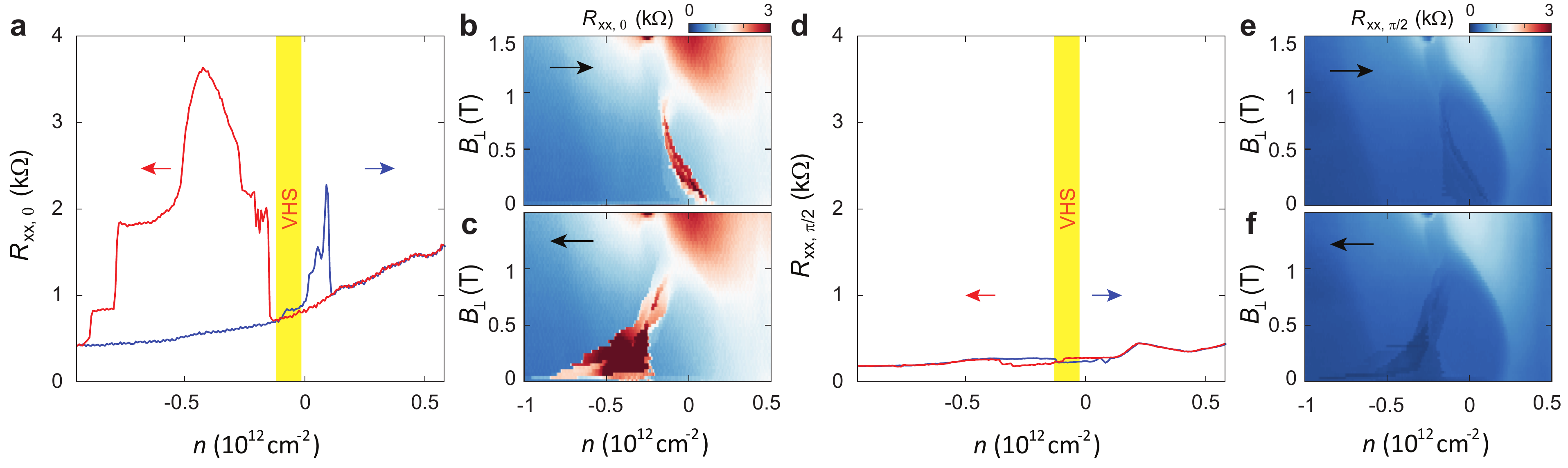}\vspace{-3mm}
\caption{\label{figS_eside} \textbf{Doping-dependent anisotropy on both sides of the VHS.} \textbf{a}, Doping hysteresis of \rxx\ measured at $\theta=0$ (roughly along the hard axis of the DHA state) and $B_\perp=50$\,mT. \textbf{b}, \textbf{c}, Maps of \rxx\ as a function of $n$ and $B_\perp$ for forward (\textbf{b}) and backward (\textbf{c}) doping sweeps. \textbf{d}-\textbf{f}, Same \rxx\ data as \textbf{a}-\textbf{c} but measured at $\theta=\pi/2$ (roughly along the easy axis of the DHA state). All data are taken at $D=-173$\,\Dunit.}
\end{figure*} 

The magnetic-field evolution of \rxx\ measured along $\theta=0$ has been discussed in Figs.~3a and b of the main text and is reproduced here as Figs.~\ref{figS_eside}b and c for direct comparison. The key result is that both hysteresis loops disappear at the same critical magnetic field, precisely when the DHA is suppressed and the Chern insulating state begins to emerge. This shared critical field shows that the two hysteretic branches are not independent phenomena, but instead originate from the same underlying electronic instability. It also provides further evidence for the strong competition between the DHA and orbital magnetism.

To confirm that the two hysteresis loops are manifestations of the same anisotropic DHA order, we further present transport measurements along the $\theta=\pi/2$ direction in Figs.~\ref{figS_eside}d-f. Along this direction, the large-resistance state disappears simultaneously on both the hole-doped and electron-doped sides. Comparing Figs.~\ref{figS_eside}b,c with Figs.~\ref{figS_eside}e,f therefore shows that the disappearance of hysteresis and the disappearance of anisotropy remain locked together. This strongly supports the interpretation that the doping hysteresis and the transport anisotropy are two manifestations of the same underlying DHA order, and that this order also persists above the VHS. At the same time, the electron-doped hysteresis cannot originate from an independent VHS above the CNP. Because the displacement field breaks particle-hole symmetry, only one relevant VHS exists on the hole-doped side of the CNP (see discussions in Supplementary Sec.~\ref{sec:asymmetry}). The hysteresis observed above the CNP must therefore still be triggered by that same VHS.

\begin{figure} [!b]
\centering 
\includegraphics[width=16cm]{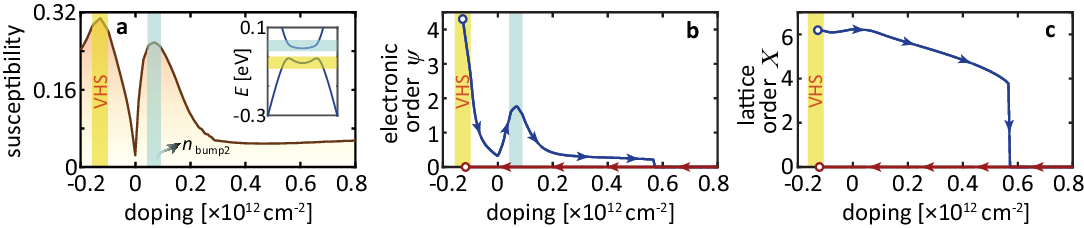} \vspace*{-3mm}
\caption{
\textbf{Doping hysteresis above the VHS produced from the phenomenological theory.} \textbf{a}, Doping dependence of the electronic susceptibility $\chi$ at $T=6.4$\,K, with the VHS and $n_{\rm bump2}$ highlighted by shaded regions. \textbf{b},\textbf{c}, Forward (blue) and backward (red) doping sweeps of the electronic order $\psi_{\mathbf{q}}$ (\textbf{b}) and the lattice order $X_{\mathbf{q}}$ (\textbf{c}), demonstrating the VHS-triggered hysteresis.
}
\label{figS:electronDopedTheory} 
\end{figure}

This electron-doped DHA can be naturally explained using the electronic structure of rhombohedral graphene and the two-order phenomenological model introduced in Supplementary Sec.~\ref{SIsec:model}. Under a negative displacement field, the electron-doped flat band also develops an enhanced density of states, which in turn produces a clear increase in the electronic susceptibility (see Fig.~\ref{figS:electronDopedTheory}a). Nevertheless, this enhancement is weaker than the corresponding VHS enhancement on the hole-doped side, primarily because of the sign of the displacement field. Consequently, although the susceptibility softens the electronic free-energy landscape, it is still not strong enough to drive the quadratic coefficient $a(T,n)$ negative, and thus it cannot independently induce stripe order.

The weaker electron-side susceptibility enhancement instead imprints into the hysteretic response, by a mechanism closely analogous to that associated with $n_{\rm bump}$ on the hole-doped side. To reveal this behavior, we continue the doping sweep from the VHS through the CNP and into the electron-doped regime. Along this path, the forward sweep (blue) plays the same role as the backward sweep in the hole-doped case of Fig.~\ref{figS:theoryHyst}: the electronic order, reflected in enhanced $R_{xx}$ and anisotropy, remains finite even after the system moves away from the VHS. Moreover, the band bottom of the first electron-doped band produces a secondary susceptibility enhancement, analogous to the one shown in Fig.~\ref{figS:theoryHyst}a. We denote this feature by $n_{\rm bump 2}$ in order to distinguish it from the hole-doped counterpart. Although this secondary enhancement is again insufficient to generate stripe order on its own, it strongly affects both $\chi$ and the coefficient $a(T,n)$, and therefore produces a pronounced peak in the electronic order near $n_{\rm bump 2}$. Upon further electron doping, the lattice gradually releases the electronic order, so that both order parameters eventually decay to zero.

When the doping is swept back toward the CNP and VHS (red lines), the system remains in the symmetric state over a broad electron-doped range until it reaches the vicinity of the VHS. There, the strong susceptibility enhancement near the VHS once again drives the stripe instability, leading to increased $R_{xx}$ and anisotropy. In this way, the hysteresis loop closes on the electron-doped side, as shown in Figs.~\ref{figS:electronDopedTheory}b,c. This overall behavior is qualitatively consistent with experiment and provides additional support for the validity of our model.

\section{Absence of doping hysteresis in positive $D$ region}\label{sec:asymmetry}

\begin{figure} [!b]
\centering 
\includegraphics[width=1\linewidth]{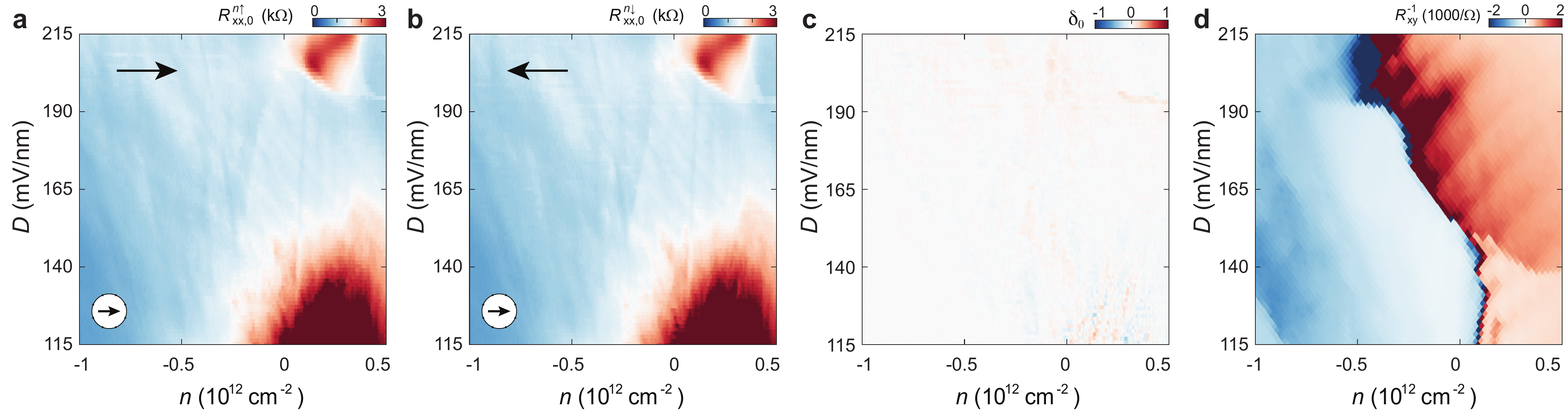} \vspace{-11mm}
\caption{\textbf{Absence of doping hysteresis in the positive-$D$ region.} \textbf{a},\textbf{b}, Maps of \rxx\ in the $n$-$D$ plane measured during the forward (\textbf{a}) and backward (\textbf{b}) doping sweeps, respectively, on the positive-$D$ side. \textbf{c}, Corresponding distribution of the hysteresis index $\delta_0$ extracted from  \textbf{a} and \textbf{b}. \textbf{d}, Inverse Hall resistance in the same $n$-$D$ phase space, antisymmetrized with respect to $\pm3.5$\,T. 
}
\label{FigS_posD} 
\end{figure}

To distinguish the electronic states associated with the opposite surfaces of rhombohedral hexalayer graphene, we repeat the same doping-sweep analysis under a positive displacement field. Figure~\ref{FigS_posD}a shows the corresponding region of the $n$-$D$ phase diagram. In this positive-$D$ region, we again identify a semimetallic phase between $D=140$\,\Dunit\ and 200\,\Dunit. However, the behavior under sweep reversal is qualitatively different from that on the negative-$D$ side discussed in the main text. As shown in Fig.~\ref{FigS_posD}b, the backward sweep follows essentially the same resistance trace as the forward sweep, showing that the doping-induced hysteresis observed for negative $D$ is entirely absent here.

We further quantify this difference using the hysteresis index $\delta_0$ defined in Eq.~\eqref{eq:defOfIndices}. Figure~\ref{FigS_posD}c shows that $\delta_0$ remains nearly zero throughout the entire positive-$D$ region and is far smaller than its typical value on the negative-$D$ side ($\delta_0\sim1$). This confirms that neither doping hysteresis nor the DHA order is present for positive $D$. To understand the origin of this difference, we further examine the antisymmetrized Hall resistance. Figure~\ref{FigS_posD}d shows that \rxy\ still undergoes a sign reversal on the positive-$D$ side, much like on the negative-$D$ side, indicating the presence of a VHS. The crucial difference, however, is that crossing this VHS is no longer sufficient to trigger the DHA order.

The absence of the DHA state on the positive-$D$ side is consistent with our theoretical picture. In the second quadrant of the $n$-$D$ phase space, due to the applied displacement field and the inter-band hybridization, hole carriers reside at the top graphene surface adjacent to the \wse. The resulting proximity-induced spin-orbit coupling splits the spin-up and spin-down bands within each valley. Such a splitting reduces the DOS and the charge instability near the VHS, suppressing the electronic susceptibility $\chi_\mathbf{q}$. This mechanism is analogous to the magnetic-field-induced suppression discussed in Sec.~\ref {SISec:magneticField}: the reduced susceptibility prevents the quadratic coefficient $a(T,n)$ in Eq.~\eqref{eq:electronFreeEnergy} from changing sign and keeps it positive throughout the relevant doping range. Consequently, the spontaneous symmetry breaking associated with the DHA state cannot be triggered in the $D>0$ and $n<0$ regime, in agreement with its absence in our experiment.

\end{widetext}

\bibliography{Lin_ref_202601}